\documentclass[aps,prb,reprint,superscriptaddress,nofootinbib,longbibliography]{revtex4-2}
\usepackage{amsmath,amssymb,bm}
\usepackage{graphicx}
\usepackage{xcolor}
\usepackage[colorlinks=true,linkcolor=blue,citecolor=blue,urlcolor=blue]{hyperref}
\usepackage{orcidlink}
\newcommand{\kk}{\mathbf{k}}
\newcommand{\AAA}{\text{\AA}}
\newcommand{\up}{\uparrow}
\newcommand{\dn}{\downarrow}
\newcommand{\dd}{\mathrm{d}}

\begin{document}
\title{Terahertz-induced conversion of a $PT$-symmetric antiferromagnet\\
into an oscillating altermagnet}

\author{Nurhaliza \surname{Jalil}}\email{nurhaliza23h@student.unhas.ac.id}
\affiliation{Research Center for Quantum Physics, National Research and Innovation Agency (BRIN), South Tangerang 15314, Indonesia}
\affiliation{Department of Physics, Hasanuddin University, Makassar 90245, Indonesia}

\author{Tasrief \surname{Surungan}\orcidlink{0000-0003-4943-7628}}\email{tasrief@unhas.ac.id}
\affiliation{Department of Physics, Hasanuddin University, Makassar 90245, Indonesia}
\author{Ahmad R. T. \surname{Nugraha}\orcidlink{0000-0002-5108-1467}}\email{ahma080@brin.go.id}
\affiliation{Research Center for Quantum Physics, National Research and Innovation Agency (BRIN), South Tangerang 15314, Indonesia}
\affiliation{Department of Engineering Physics, School of Electrical Engineering, Telkom University, Bandung 40257, Indonesia}
\date{\today}

\begin{abstract}
Opposite spins can share the same band energy in a collinear antiferromagnet even though the local magnetic moments are large. When inversion exchanges the two magnetic sublattices, a terahertz pulse can lift this degeneracy by displacing the ions. We derive a symmetry rule that identifies which field directions and lattice vibrations produce a splitting that changes sign across momentum space, the defining band signature of an altermagnet. The frequency-dependent response contains a direct electronic contribution and a resonant contribution from infrared-active vibrations. In a tight-binding model of a buckled square layer, a pulse at 5~THz with a peak field of 0.7~MV/cm produces a valence-band splitting of 74~meV that reverses every 100~fs. Simulated spin-resolved photoemission follows this reversal. In a honeycomb layer, rotating the in-plane polarization rotates the splitting pattern in the opposite direction through half the angle. For a hole-doped square layer, a single obliquely incident pulse can both displace the ions and drive the carriers. Their correlated motion produces a rectified spin current whose phonon contribution changes sign across resonance.
\end{abstract}
\maketitle

\section{Introduction}\label{sec:intro}

Neutron diffraction on MnO provided early evidence that magnetic moments can form an ordered pattern even when the net magnetization vanishes~\cite{Shull1949}. In a collinear antiferromagnet with two equivalent magnetic sublattices, the moments on one sublattice point in the opposite direction to those on the other. The difference between the two sublattice magnetizations defines the N\'eel vector. Its two opposite orientations can encode information with little stray magnetic field, although distinguishing them electrically can be difficult~\cite{Jungwirth2016,Baltz2018,Wadley2016}. The symmetry relating the sublattices also determines whether the electronic bands can distinguish opposite spins. In many collinear antiferromagnets, a translation or a spatial inversion exchanges the two sublattices. In the absence of spin-orbit coupling, either symmetry gives spin-up and spin-down states the same energy at each crystal momentum. When inversion ($P$) exchanges the sublattices, the magnetic order is preserved by inversion followed by time reversal ($T$). This combined symmetry is denoted by $PT$.

A different band structure is possible when a crystal rotation relates the opposite-spin sublattices. A rotation generally changes the direction of the crystal momentum, so a spin-up state at $\mathbf{k}$ is paired with a spin-down state at the rotated momentum. At the same $\mathbf{k}$, the two spins can have different energies. The resulting splitting has the same value at $\mathbf{k}$ and $-\mathbf{k}$ and reverses sign between directions related by the sublattice-exchanging rotation~\cite{Hayami2019,Yuan2020,Smejkal2022a,Smejkal2022b}. This combination of compensated magnetic order and alternating spin splitting is called \emph{altermagnetism}. Recently, photoemission measurements have revealed signatures of this band structure in MnTe, CrSb, and layered vanadium oxychalcogenides~\cite{Krempasky2024,Lee2024,Reimers2024,Jiang2025,Zhang2025}. The directional dependence is also important for transport properties. If carriers of opposite spin conduct more readily along different crystal directions, an applied electric field can generate a spin current~\cite{Gonzalez2021,Bai2022}.

These findings have motivated efforts to induce spin splitting in antiferromagnets whose bands are spin degenerate in equilibrium. When inversion exchanges the magnetic sublattices, a static electric field, a polar displacement of the ions, or ferroelectric order can lift the degeneracy~\cite{Mazin2023,Smejkal2024,Duan2025,Gu2025}. Light can also modify the electronic states directly. For example, circularly polarized light can produce an odd-parity splitting, whose sign reverses when $\mathbf{k}$ is replaced by $-\mathbf{k}$~\cite{Huang2026,Zhu2026,Li2026}. Another route uses light to drive a lattice vibration. Calculations for MnPS$_3$ have identified infrared-active phonons, lattice vibrations that couple directly to an electric field, whose displacements split the bands even without spin-orbit coupling~\cite{Rajpurohit2026}. Other studies have examined nonlinear lattice distortions in antiferromagnets~\cite{Yuan2026,Cardenas2026} and proposed that exciting a selected phonon can change the magnetic symmetry of altermagnetic MnTe~\cite{Wang2026}.  However, the splitting calculated for a fixed ionic displacement does not establish how the bands evolve during and after a light pulse. The electric field acts directly on the electrons and also sets the ions in motion. Near a phonon resonance, the ionic motion can lag behind the field and persist after the pulse has passed. The magnitude and timing of these two contributions determine when the spin splitting reverses and how much of it a photoemission probe of finite duration can resolve. For transport, the timing plays a role in a different way. Even if the splitting averages to zero over a cycle, the pulse can transfer spin if the carrier motion reverses in step with the splitting.

In this work, we derive a symmetry selection rule that identifies which field directions and lattice vibrations can split the bands of a collinear antiferromagnet. We then obtain a frequency-dependent susceptibility that relates the magnitude and phase of the splitting to the applied terahertz field. We evaluate this response in tight-binding models of buckled square and honeycomb layers that explicitly include the ligand atoms. In the square layer, a polar vibration produces an oscillating $d$-wave splitting with opposite signs along the two crystal axes. We calculate how its reversal appears in time- and spin-resolved photoemission. In the honeycomb layer, rotating the in-plane polarization rotates the $d$-wave pattern in the opposite direction through half the angle. Finally, we calculate the net spin transferred in a hole-doped square layer by a single obliquely incident pulse. Its out-of-plane electric field drives the lattice vibration, while its in-plane field drives the carriers.

\section{Theory and lattice models}\label{sec:theory}

\subsection{Magnetic symmetry and selection rules}\label{sec:rule}

We consider a collinear magnet with rigid ordered moments and negligible spin-orbit coupling. Spin along the N\'eel axis is conserved. The Hamiltonian for spin $s=\pm1$ is
\begin{equation}
 H_s=H_0+sV_N,
 \label{eq:Hs}
\end{equation}
where $H_0$ contains the spin-independent kinetic and potential energies, and $V_N$ is the staggered exchange potential. In a crystal with two equivalent magnetic sublattices, each space-group operation $g$ of $H_0$ preserves or exchanges the sublattices. Thus
\begin{equation}
 gV_Ng^{-1}=\chi_N(g)V_N,\qquad \chi_N(g)=\pm1 .
 \label{eq:chiN}
\end{equation}
The signs form a one-dimensional representation $\Gamma_N$ of the chemical space group~\cite{McClarty2024,Roig2024}. An operation with $\chi_N=-1$ corresponds to $[C_2\Vert g]$ in spin-group notation, where $C_2$ reverses the spin direction~\cite{Liu2022}.

Let $R_g$ be the point operation associated with $g$, and define the splitting of band $n$ as $\Delta_n(\kk)=E_{n\up}(\kk)-E_{n\dn}(\kk)$. Since $gH_sg^{-1}=H_{\chi_N(g)s}$, a Bloch state at $\kk$ and its image at $R_g\kk$ have the same energy. Furthermore, for a real scalar potential and no orbital magnetic field, complex conjugation within a fixed spin block relates $\kk$ to $-\kk$. The two constraints are
\begin{align}
 \Delta_n(R_g\kk)&=\chi_N(g)\Delta_n(\kk),\label{eq:rule0}\\
 \Delta_n(-\kk)&=\Delta_n(\kk).\label{eq:even}
\end{align}
A sublattice-exchanging translation leaves $\kk$ fixed and forces $\Delta_n=0$. A sublattice-exchanging inversion $P$ also forces $\Delta_n=0$, because Eqs.~\eqref{eq:rule0} and \eqref{eq:even} then give opposite parities. The latter case has combined inversion and time-reversal ($PT$) symmetry. If a rotation exchanges the sublattices, a finite even-parity splitting can satisfy both equations.

Now add a spin-independent perturbation $\sum_i F_iW_i$, where $F_i$ are field components or mode coordinates. In a real orthonormal basis they transform as $F\mapsto D(g)F$ in a representation $\Gamma_F$. Transforming the perturbation together with the crystal gives
\begin{equation}
 \Delta_n(R_g\kk;D(g)F)=\chi_N(g)\Delta_n(\kk;F).
 \label{eq:rule1}
\end{equation}
For a degenerate parent band, write $\Delta_n(\kk;F)=\sum_i\Lambda_{n,i}(\kk)F_i+O(F^2)$. Comparison of the coefficients on the two sides gives
\begin{equation}
 \Lambda_{n,i}(R_g\kk)=\chi_N(g)\sum_jD_{ij}(g)\Lambda_{n,j}(\kk).
 \label{eq:rule}
\end{equation}
The linear splitting therefore transforms as $\Gamma_N\otimes\Gamma_F$. For an instantaneous real perturbation the vertex must also be even in momentum. At order $m$ in a static amplitude, the coefficients transform with the $m$th symmetric power of $\Gamma_F$.

Two consequences distinguish the magnetic lattices in Table~\ref{tab:rules}. First, a spatially uniform electric field and a zone-center phonon are even under every chemical translation. If a translation exchanges the spins, the degeneracy persists to all orders as long as the driven state retains that translation. A finite-wave-vector drive or a spontaneously condensed mode can remove this protection~\cite{Yuan2026,Cardenas2026}. Second, in an inversion-linked antiferromagnet, Eq.~\eqref{eq:rule1} for a polar field gives $\Delta_n(\kk;-F)=-\Delta_n(\kk;F)$. Only odd powers can contribute to the even-in-momentum splitting in this channel. An intensity perturbation or an inversion-even Raman displacement preserves the degeneracy within these assumptions. Circular Floquet driving can evade the fixed-spin reality constraint and produce an odd-in-momentum splitting~\cite{Huang2026,Zhu2026,Li2026}.

The field direction fixes the allowed momentum dependence. In the tetragonal examples of Table~\ref{tab:rules}, the $E_g$ basis functions $k_xk_z$ and $k_yk_z$ vanish in the strictly two-dimensional momentum plane but can contribute in a three-dimensional stack. For example, a nontrivial one-dimensional product representation enforces a sign change under at least one symmetry operation. An identity representation allows a momentum-independent component, although the splitting can still vary across the zone. Exact symmetry compensation at finite amplitude requires a surviving operation that relates the two opposite-spin sublattices. Section~\ref{sec:honey} illustrates the difference between this condition and a leading-order $d$-wave pattern.

\begin{table*}[t]
\caption{Leading even-parity spin splitting for representative idealized lattices without spin-orbit coupling. $\Gamma_N$ describes the N\'eel order. The two field columns refer to linear response. The last column refers to the instantaneous intensity channel.}\label{tab:rules}
\begin{ruledtabular}
\begin{tabular}{p{0.275\textwidth}p{0.183\textwidth}p{0.181\textwidth}p{0.168\textwidth}c}
Lattice & Sublattice link and $\Gamma_N$ & Normal field $E_z$ & In-plane field & $E_iE_j$ \\
\hline
Doubled magnetic cell (e.g., NiO, MnO) & Translation, zone boundary & Forbidden & Forbidden & Forbidden \\
Buckled square layer, FeSe type~\cite{Mazin2023} & Inversion and glide, $B_{2u}$ & $B_{1g}$, $d_{x^2-y^2}$ & $E_g$, absent in 2D & Forbidden \\
Honeycomb N\'eel layer, ideal $D_{3d}$ & Inversion, $A_{1u}$ & $A_{2g}$, $i$ wave & $E_g$, $d$ wave & Forbidden \\
Tetragonal layer pair with sublattices at $\pm z$ & Inversion and mirror, $A_{2u}$ & $A_{1g}$, constant allowed & $E_g$, $d_{xz},d_{yz}$ & Forbidden
\end{tabular}
\end{ruledtabular}
\end{table*}

\subsection{Electronic and lattice contributions to the susceptibility}\label{sec:chi}

For photon energies well below the relevant interband separations, we approximate the clamped-ion electronic response by its static vertex, $\Lambda^{\mathrm{el}}_{n,i}(\kk)=\partial\Delta_n(\kk)/\partial E_i$. The field also exerts a force on an infrared-active mode $\nu$. With coordinate $u_\nu$, effective mass $M_\nu$, frequency $\Omega_\nu$, damping rate $\gamma_\nu$, and dimensionless mode charge $Z^*_{\nu,i}$, the harmonic equation of motion is~\cite{BornHuang,Gonze1997}
\begin{equation}
 M_\nu(\ddot u_\nu+2\gamma_\nu\dot u_\nu+\Omega_\nu^2u_\nu)
     =e\sum_iZ^*_{\nu,i}E_i(t),
 \label{eq:osc}
\end{equation}
where $e>0$. Using $f(\omega)=\int\dd t\,f(t)e^{i\omega t}$ gives $u_\nu(\omega)=\sum_i\chi^u_{\nu,i}(\omega)E_i(\omega)$, with
\begin{equation}
 \chi^u_{\nu,i}(\omega)=\frac{eZ^*_{\nu,i}/M_\nu}
 {\Omega_\nu^2-\omega^2-2i\gamma_\nu\omega}.
 \label{eq:chiu}
\end{equation}
At a fixed crystal momentum, the frozen-phonon derivative $\Lambda^\nu_n(\kk)=\partial\Delta_n(\kk)/\partial u_\nu$ measures how strongly this motion splits a band. If the electrons follow the displacement adiabatically, the total linear response is
\begin{align}
 \Delta_n(\kk,\omega)&=\sum_i\chi_{n,i}(\kk,\omega)E_i(\omega),\nonumber\\
 \chi_{n,i}(\kk,\omega)&=\Lambda^{\mathrm{el}}_{n,i}(\kk)
       +\sum_\nu\Lambda^\nu_n(\kk)\chi^u_{\nu,i}(\omega).
 \label{eq:chi}
\end{align}
We call $\chi_{n,i}$ the dynamical altermagnetoelectric susceptibility. Its static limit connects to electric-field-induced altermagnetism~\cite{Mazin2023,Smejkal2024}. At resonance the magnitude of the ionic contribution exceeds its static value by $\Omega_\nu/(2\gamma_\nu)$, and the displacement is in quadrature with the driving force. After a pulse, an underdamped mode continues to oscillate with envelope $e^{-\gamma_\nu t}$. Section~\ref{sec:arpes} tests the adiabatic approximation independently by propagating the electronic state.

\subsection{Ligand-resolved lattice Hamiltonians}\label{sec:model}

\begin{figure*}[t]
\centering\includegraphics[width=\textwidth]{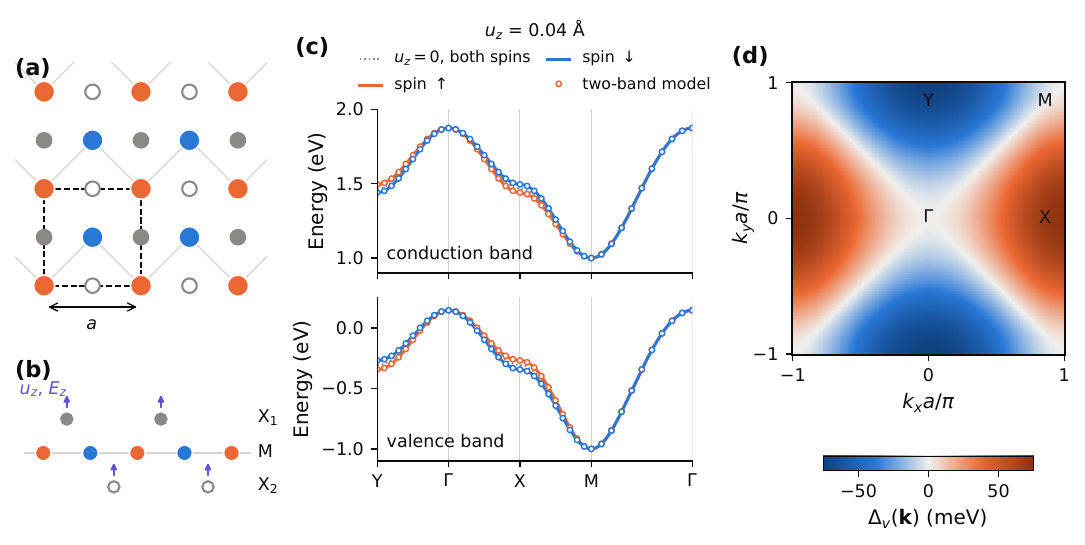}
\caption{Structure and spin splitting of the buckled square layer. (a) Top view of magnetic sites M$_A$ (orange) and M$_B$ (blue), and ligands above (filled gray) and below (open) the plane. The dashed square marks one unit cell. (b) Side view of the polar mode. Both ligand layers move in the same direction relative to the magnetic sites. (c) Bands for a displacement $u_z=0.04$~\AAA. Lines and circles give the four-band calculation and the self-consistent two-band reduction, respectively. (d) Valence-band splitting $\Delta_v=E_{v\up}-E_{v\dn}$. The two signs are exchanged by a fourfold rotation, and the diagonals are nodal lines.}\label{fig:lattice}
\end{figure*}

The buckled square layer in Fig.~\ref{fig:lattice} has magnetic sites M$_A=(0,0,0)$ and M$_B=(a/2,a/2,0)$, with ligands X$_1=(0,a/2,h)$ and X$_2=(a/2,0,-h)$. Inversion about the midpoint of an M$_A$--M$_B$ bond exchanges both pairs of sites. A translation by $(a/2,a/2,0)$ fails to exchange the ligands because they sit at different heights. Setting $h=0$ restores this translation and provides a control lattice.

Each site carries one effective $s$-like orbital. The magnetic on-site energies are $sJ$ and $-sJ$, and the ligand energy is $\epsilon_X$. We retain metal-ligand and nearest-neighbor metal-metal hopping. For a bond of equilibrium length $d_0$ the hopping is
\begin{equation}
 t(d)=-V\exp[-\beta(d-d_0)].
 \label{eq:hop}
\end{equation}
Lattice displacements enter through atomic positions. The illustrative slope $\beta d_0=3.4$ for the metal-ligand bonds is of the order used in two-center descriptions of metal-ligand bonding~\cite{HarrisonStraub}. A normal field adds the on-site energy $eE_zz$, and a polar displacement $u_z$ shifts both ligand layers relative to the magnetic plane. Table~\ref{tab:par} lists the parameters.

\begin{table}[b]
\caption{Parameters of the square layer and its infrared-active mode. $M$ is expressed in atomic mass units.}\label{tab:par}
\begin{ruledtabular}
\begin{tabular}{llll}
$a$ & $4.0$~\AAA & $J$ & $1.0$~eV\\
$h$ & $1.4$~\AAA & $\epsilon_X$ & $-4.0$~eV\\
$d_0$ & $2.44$~\AAA & $V_{MX}$ & $0.8$~eV\\
$\beta$ & $1.4$~\AAA$^{-1}$ & $V_{MM}$ & $0.2$~eV\\
$\Omega/(2\pi)$ & $5$~THz & $\gamma$ & $0.5$~ps$^{-1}$\\
$M$ & $30$~u & $Z^*$ & $-2$
\end{tabular}
\end{ruledtabular}
\end{table}

For the honeycomb calculation we use an ideal $D_{3d}$ N\'eel layer with magnetic spacing $3.5$~\AAA\ and edge-sharing ligand octahedra at heights $\pm1.5$~\AAA. Six ligand orbitals and one bridge orbital at the hexagon center accompany the two magnetic orbitals. The bridge represents the P$_2$ dimer in the MnPS$_3$-type structure. The additional parameters are $V_{XX}=0.5$~eV, $V_{CX}=1$~eV, and $\epsilon_C=-2$~eV. In this model the bridge breaks an extra translation of the ligand network that would otherwise suppress the splitting. The polar mode shifts all nonmagnetic sites by the same vector $\mathbf u$ relative to the magnetic sites.

\subsection{Effective two-band model and splitting vertices}\label{sec:downfold}

Eliminating the square-layer ligands gives an energy-dependent eigenproblem for the two magnetic orbitals. Appendix~\ref{app:downfold} derives the resulting Hamiltonian,
\begin{equation}
 H_s^{\mathrm{eff}}=\epsilon_0\tau_0+d_x\tau_x+(sJ+Q a_d)\tau_z ,
 \label{eq:H2}
\end{equation}
where the Pauli matrices act on sublattices $A,B$. In a real sublattice gauge,
\begin{align}
 \epsilon_0&=(g_u+g_l)(2+\cos k_xa+\cos k_ya),\nonumber\\
 d_x&=4(g_u+g_l-V_{MM})\cos(k_xa/2)\cos(k_ya/2),\nonumber\\
 a_d&=\cos k_xa-\cos k_ya,\qquad Q=g_l-g_u.
 \label{eq:terms}
\end{align}
Here $g_{u,l}=t_{u,l}^2/D_{u,l}$, $t_{u,l}=t(d_{u,l})$, $d_{u,l}=[a^2/4+(h\pm u_z)^2]^{1/2}$, and $D_{u,l}=E-\epsilon_X-eE_z(u_z\pm h)$. The upper ligand mediates hopping between $A$ sites along $y$ and between $B$ sites along $x$. The lower ligand exchanges these roles. A positive displacement strengthens the path through the lower ligand and weakens the path through the upper one. Their difference $Q$ supplies the $d$-wave term in the minimal two-sublattice Hamiltonian~\cite{Roig2024,Brekke2023,Antonenko2025}.

At fixed energy, expansion of the bond lengths and ligand energies gives the first-order contribution
\begin{equation}
 Q^{(1)}=\frac{4\beta hV_{MX}^2}{d_0 D}\,u_z
          -\frac{2ehV_{MX}^2}{D^2}\,E_z,\qquad D=E-\epsilon_X .
 \label{eq:Q}
\end{equation}
For a constant reference energy, the eigenvalues of Eq.~\eqref{eq:H2} are $\epsilon_0\pm[d_x^2+(sJ+Qa_d)^2]^{1/2}$. Expansion for $|Qa_d|\ll |J|$ yields
\begin{equation}
 \Delta_{c,v}(\kk)\simeq\pm\frac{2JQ a_d(\kk)}{\sqrt{d_x^2(\kk)+J^2}},
 \label{eq:Dlin}
\end{equation}
where $+$ labels the conduction band and $-$ the valence band. The splitting vanishes with either $J$ or $Q$. At X $=(\pi/a,0)$ the sublattices decouple, and the exact linear coefficient includes the magnetic-orbital weight,
\begin{equation}
 \Delta_v^{(1)}(\mathrm X)=4 Z_w Q^{(1)},\qquad
 Z_w=\left(1+\frac{4V_{MX}^2}{D^2}\right)^{-1},
 \label{eq:DX}
\end{equation}
with $D=E_v(\mathrm X)-\epsilon_X$ evaluated in equilibrium. The ionic and electronic vertices are thus $16Z_w\beta hV_{MX}^2/(d_0D)$ and $-8Z_wehV_{MX}^2/D^2$, respectively.

\section{Results and discussion}\label{sec:results}

\subsection{Symmetry tests and static splitting}\label{sec:numrule}

The planar and buckled square layers differ only in the ligand height, so they isolate the role of the sublattice-exchanging translation. We diagonalized the Hamiltonian for both spins on a $48\times48$ momentum grid. In the buckled layer, $u_z=0.04$~\AAA\ gives a valence-band splitting of $+75.0$~meV at X and $-75.0$~meV at Y [Fig.~\ref{fig:lattice}(c,d)]. The zone average vanishes to numerical precision. At fixed ionic positions, $E_z=1$~MV/cm gives a maximum splitting of $4.4$~meV. Both perturbations preserve a sublattice-exchanging rotation and produce the same $d_{x^2-y^2}$ symmetry.

\begin{figure*}[t]
\centering\includegraphics[width=\textwidth]{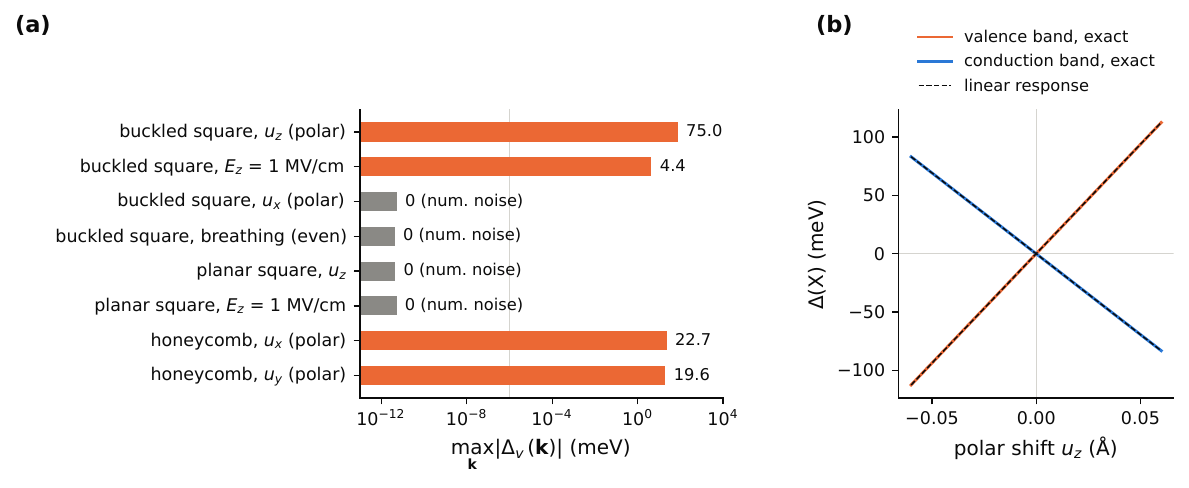}
\caption{Static tests of the selection rule. (a) Maximum absolute valence-band splitting across the Brillouin zone for displacements of $0.04$~\AAA\ or a clamped-ion field of $1$~MV/cm. Orange bars denote allowed responses. For the gray bars the residual values are below $10^{-11}$~meV. (b) Splitting at X in the buckled layer. The four-band calculation (solid) and the linear vertices (dashed) agree over the displacement range shown.}\label{fig:rules}
\end{figure*}

Two controls preserve degeneracy in the buckled layer [Fig.~\ref{fig:rules}(a)]. An in-plane ligand shift preserves the glide that exchanges the spins at fixed in-plane momentum. A breathing displacement, with the two ligand layers moving in opposite directions, preserves inversion. In the planar layer both a uniform $u_z$ and a normal electric field preserve the sublattice-exchanging translation. The residual splitting for all four controls is at numerical roundoff.

At X the calculated slopes are $\Lambda_v^{\mathrm{ion}}=1.874$~eV/\AAA\ and $\Lambda_v^{\mathrm{el}}=-0.4425$~$e$\AAA. With $E_v(\mathrm X)=-0.307$~eV, $D=3.693$~eV, and $Z_w=0.842$, Eq.~\eqref{eq:DX} gives the same values to four significant figures. The splitting changes sign with the displacement and remains nearly linear through $|u_z|=0.06$~\AAA\ [Fig.~\ref{fig:rules}(b)]. The energy-dependent two-band solution reproduces the four-band magnetic bands to machine precision along the plotted path. Fixing the reference energy at $-J$ or $+J$ introduces deviations of up to $0.21$~eV. We therefore use the full Hamiltonian for the driven response and transport.

\subsection{Phonon resonance and time-dependent splitting}\label{sec:dyn}

\begin{figure*}[t]
\centering\includegraphics[width=\textwidth]{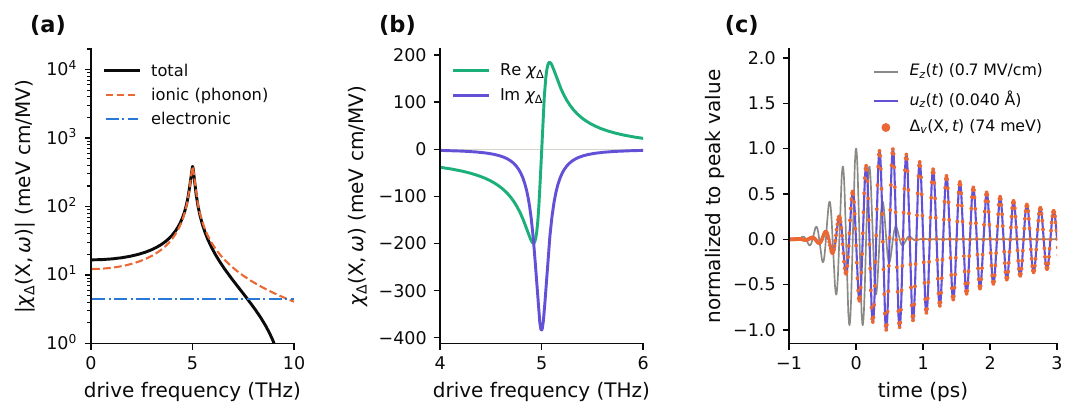}
\caption{Susceptibility and pulse response of the square layer at X. (a) Magnitudes of the electronic, ionic, and total contributions to the valence-band susceptibility. (b) Real and imaginary parts of the total near the phonon resonance. (c) Normalized field, displacement, and instantaneous four-band splitting for a $5$~THz Gaussian pulse. The legend gives the absolute peak of each trace.}\label{fig:chi}
\end{figure*}

For the mode in Table~\ref{tab:par}, the period is $200$~fs, the amplitude lifetime is $1/\gamma=2$~ps, and the quality factor is $\Omega/(2\gamma)=31.4$. Figure~\ref{fig:chi}(a,b) shows the susceptibility of the valence band at X. At zero frequency the ionic and electronic contributions have the same sign, the former is 2.8 times larger, and the total magnitude is $16.6$~meV per MV/cm. At resonance the ionic contribution is 87 times the clamped-ion contribution and the total magnitude reaches $384$~meV per MV/cm. These values describe a monochromatic response. A pulse of finite duration does not drive the oscillator to its steady-state amplitude.

We integrated Eq.~\eqref{eq:osc} for $E_z(t)=E_0\exp[-t^2/(2\sigma^2)]\cos\Omega t$, with $E_0=0.7$~MV/cm and $\sigma=300$~fs. Phase-stable multicycle terahertz pulses and intense single-cycle fields have been demonstrated experimentally~\cite{Liu2017,Hirori2011,Kampfrath2013}, and coherent polar displacements can reach a few percent of a bond length~\cite{Forst2011,Disa2021}. The model gives $\max|u_z|=0.0397$~\AAA\ at $t=450$~fs and $\max|\Delta_v(\mathrm X)|=74.4$~meV [Fig.~\ref{fig:chi}(c)]. The instantaneous splitting from the full Hamiltonian agrees with the linear response to within $0.1$~meV. After the pulse, the splitting rings with the lattice, reversing approximately every $100$~fs. Reversing the field reverses the splitting at a fixed delay. This is a tight-binding estimate for an illustrative mode and internal field. A comparison with a material requires its measured or calculated mode parameters.

\subsection{Time- and spin-resolved photoemission}\label{sec:arpes}

A finite probe pulse samples several lattice configurations. To find how much of the instantaneous splitting would appear in photoemission, we propagated the occupied valence state of each spin with the full $H_s(\kk,t)$, using $u_z(t)$ and $E_z(t)$ from Sec.~\ref{sec:dyn}. A unitary midpoint step $\exp[-iH_s(\kk,t+\delta t/2)\delta t/\hbar]$ with $\delta t=0.5$~fs evolves the initial equilibrium Bloch state without imposing adiabatic following. In the orbital-diagonal, equal-weight probe approximation, the intensity is~\cite{Freericks2009}
\begin{equation}
 I_s(\kk,\omega,t_p)=\sum_\alpha
 \left|\int\dd t\,s(t-t_p)e^{i\omega t}\psi_{s\alpha}(\kk,t)\right|^2 ,
 \label{eq:arpes}
\end{equation}
up to a common normalization. Appendix~\ref{app:arpes} derives this expression and the energy and time widths of the Gaussian probe. Spin- and time-resolved photoemission can access the predicted reversal, and related experiments have tracked coherent-phonon band oscillations~\cite{Boschini2024,Gerber2017}.

\begin{figure*}[t]
\centering\includegraphics[width=\textwidth]{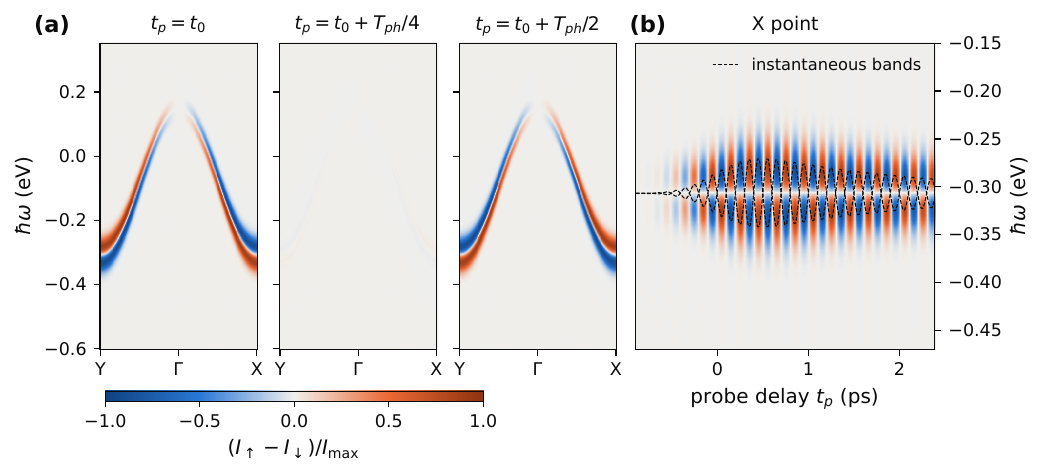}
\caption{Simulated spin-resolved photoemission of the valence band. (a) Spin contrast $I_\up-I_\dn$ along Y--$\Gamma$--X at the first delay shown, $t_0=450$~fs, and a quarter and a half phonon period later. The signed contrast nearly vanishes at a quarter period and reverses at a half period. (b) Delay scan at X. Dashed curves give the instantaneous energies of the two spins. The Gaussian probe has full widths at half maximum of $50$~fs in time and $37$~meV in energy.}\label{fig:arpes}
\end{figure*}

At $t_0=450$~fs the displacement is negative in the adopted sign convention. The spin-up valence band therefore lies below the spin-down band at X and above it at Y [Fig.~\ref{fig:arpes}(a)]. A quarter period later the spin contrast is weak. A half period later the ordering reverses. Along the simulated momentum path the largest loss of weight from the instantaneous valence band is about $10^{-8}$, consistent with $\hbar\Omega/(2J)\simeq0.01$ for a phonon energy of $20.7$~meV. The delay scan at X follows the instantaneous band motion [Fig.~\ref{fig:arpes}(b)], but the largest separation of the spin-resolved spectral peaks is $51$~meV. The $50$~fs probe averages over a substantial fraction of the $200$~fs cycle. Shortening it improves time resolution at the cost of energy resolution. For this Gaussian probe the product of the two full widths is $4\hbar\ln2\simeq1.83$~eV\,fs.

\subsection{Polarization dependence of the \texorpdfstring{$d$}{d}-wave pattern on the honeycomb lattice}\label{sec:honey}

The square layer requires a field normal to the plane. The honeycomb layer permits an in-plane drive and can therefore be excited at normal incidence. In the ideal $D_{3d}$ model, the N\'eel order transforms as $A_{1u}$ and the polar displacement as $E_u$. Their product is $E_g$, with leading momentum harmonics $k_x^2-k_y^2$ and $2k_xk_y$. A threefold rotation multiplies $u_x+iu_y$ by $e^{2\pi i/3}$ and $(k_x+ik_y)^2$ by $e^{4\pi i/3}$. Their product is invariant. Writing $\mathbf u=u(\cos\varphi,\sin\varphi)$ and $\kk=k(\cos\vartheta,\sin\vartheta)$, the leading real coupling near $\Gamma$ takes the form
\begin{equation}
 \Delta_v(\kk)=c\,u k^2\cos(2\vartheta+\varphi+\varphi_0).
 \label{eq:steer}
\end{equation}
The crystal axes fix the constant phase $\varphi_0$. The positive antinode rotates by $-\varphi/2$ when the polarization is rotated by $\varphi$, with its orientation defined modulo $180^\circ$.

\begin{figure*}[t]
\centering\includegraphics[width=\textwidth]{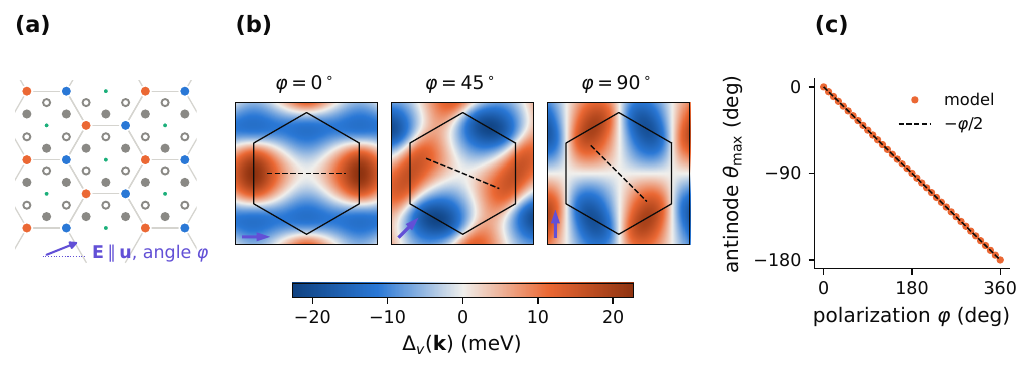}
\caption{Polarization dependence of the honeycomb-layer splitting. (a) Magnetic sites (orange and blue), upper and lower ligands (filled and open gray circles), and bridge sites (green). (b) Valence-band splitting for a $0.04$~\AAA\ displacement at three angles $\varphi$. The arrows indicate the displacement, the hexagons delimit the Brillouin zone, and dashed lines mark the positive antinode near $\Gamma$. All three maps share the color scale below them. (c) Antinode angle from the second angular harmonic on a circle of radius $0.25$~\AAA$^{-1}$ about $\Gamma$.}\label{fig:honey}
\end{figure*}

A displacement of $0.04$~\AAA\ gives a maximum splitting of about $23$~meV [Fig.~\ref{fig:honey}(b)]. On the momentum circle used in Fig.~\ref{fig:honey}(c), the second harmonic has an amplitude of $6.35$~meV. Its phase increases with $\varphi$ with a fitted slope of $1.0000$, giving the negative half-angle rotation of the antinode. The global symmetry still depends on the direction of the drive. For a displacement perpendicular to a magnetic bond (e.g., $\varphi=30^\circ$ or $90^\circ$), a sublattice-exchanging mirror survives, and the zone average of $\Delta_v$ vanishes. For a displacement along a bond at $\varphi=0$, the average is $-0.018$~meV and scales as $u^3$. This weak fully symmetric contribution is allowed in $\Gamma_N\otimes\mathrm{Sym}^3\Gamma_F$. The $d$-wave result at a generic angle thus describes the leading response. An out-of-plane displacement accesses the higher-order $i$-wave momentum harmonic and yields only $0.1$~meV in this model.

\subsection{Rectified spin current in a hole-doped layer}\label{sec:spin}

\begin{figure*}[t]
\centering\includegraphics[width=\textwidth]{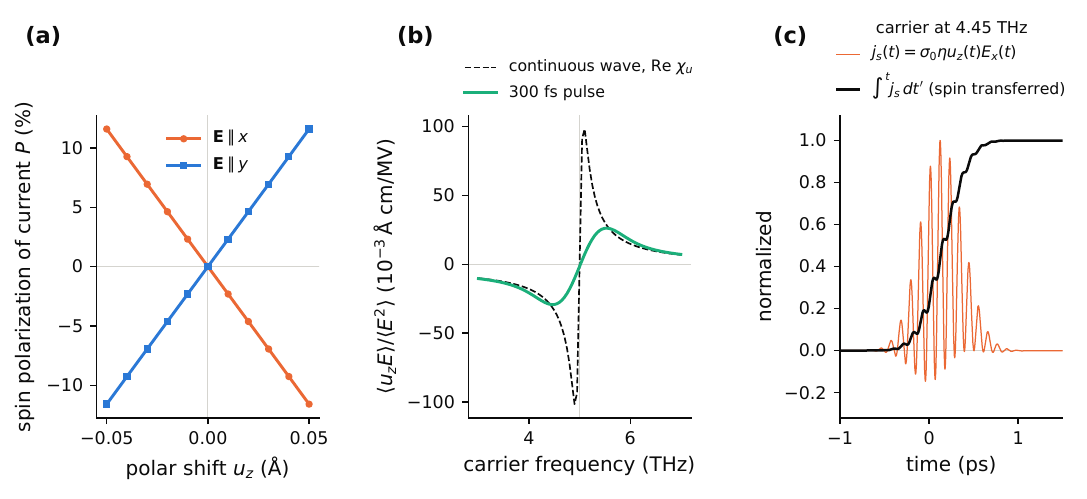}
\caption{Spin-current rectification in the hole-doped square layer. (a) Spin polarization of a current driven along $x$ or $y$. (b) Phonon rectification factor for a continuous wave and for a Gaussian pulse with $\sigma=300$~fs. The vertical line marks the mode frequency. (c) Longitudinal spin current in charge-current units and its time integral for a pulse at $4.45$~THz, internal incidence angle $45^\circ$, and in-plane field along $x$. Each trace is divided by its own maximum absolute value. The current sign includes the negative slope $\eta$ in (a).}\label{fig:spin}
\end{figure*}

The spin splitting reverses every half period. A current can nevertheless accumulate if the sign of the carrier drift reverses at the same time. To quantify this effect, we placed the chemical potential $0.15$~eV below the valence-band maximum of the square layer and calculated the two spin conductivities at $k_BT=25$~meV in the constant-relaxation-time approximation. Appendix~\ref{app:boltz} specifies the velocity calculation and the current convention. For a field along $x$, the calculated current polarization is
\begin{equation}
 P=\frac{\sigma^\up_{xx}-\sigma^\dn_{xx}}{\sigma^\up_{xx}+\sigma^\dn_{xx}}
    \simeq\eta u_z,\qquad \eta=-2.32~\AAA^{-1}.
 \label{eq:P}
\end{equation}
The sign reverses for a field along $y$. At $u_z=0.04$~\AAA\ the magnitude reaches about $9\%$ [Fig.~\ref{fig:spin}(a)].

Consider a linearly polarized pulse whose electric field lies in the plane of incidence. For internal propagation angle $\theta$ from the normal, choose field projections $E_z=E\sin\theta$ and $E_\parallel=E\cos\theta$. The former drives the phonon and the latter drives the carriers. Let $\psi$ be the azimuth of the in-plane field relative to $x$, and let $\sigma_0$ be the equilibrium charge conductivity. If $\omega\tau\ll1$, the carrier drift follows the instantaneous field. In charge-current units the longitudinal spin current is
\begin{equation}
 j_s^\parallel(t)=\sigma_0\eta\cos(2\psi)\,u_z(t)E_\parallel(t).
 \label{eq:js}
\end{equation}
The transverse component has angular factor $-\sin(2\psi)$. A continuous wave of peak amplitude $E_0$ gives the cycle-averaged ionic contribution
\begin{equation}
 \langle j_s^\parallel\rangle=
 \tfrac14\sigma_0\eta E_0^2\sin(2\theta)\cos(2\psi)\,
                     \mathrm{Re}\,\chi^u(\omega).
 \label{eq:rect}
\end{equation}
The spin-summed conductivity has no term linear in $u_z$, so this quadratic rectified term carries spin with no corresponding dc charge current in the model. The ordinary charge current still oscillates during the pulse. Reversing the N\'eel vector exchanges the two spin conductivities and reverses the spin current. Reversing the entire electric field reverses both factors in Eq.~\eqref{eq:js} and leaves the rectified term unchanged.

The real part of $\chi^u$ changes sign at resonance. At $\omega=\Omega$ the displacement and driving field are in quadrature, so the monochromatic ionic contribution to Eq.~\eqref{eq:rect} vanishes even though the splitting is large. For weak damping the extrema lie near $\Omega\pm\gamma$. The lower-frequency extremum in Fig.~\ref{fig:spin}(b) has magnitude $0.104$~\AAA\,cm/MV at $4.92$~THz. The finite bandwidth of a $300$~fs pulse broadens the response. The largest magnitude of the calculated pulse ratio is $0.029$~\AAA\,cm/MV at $4.45$~THz. A clamped-ion contribution to the conductivity anisotropy could add a smooth background. A finite carrier relaxation time can also mix the real and imaginary phonon responses. Thus the precise zero of the total current depends on the transport regime.

For an internal peak field of $1$~MV/cm, $\theta=45^\circ$, and $\psi=0$, the $4.45$~THz pulse drives $|u_z|$ to $0.028$~\AAA\ and the instantaneous $|P|$ to $6.6\%$. The signed integral $\int j_s^\parallel\dd t$, divided by the total charge moved back and forth, $\sigma_0\int|E_\parallel|\dd t$, is $+0.027$ [Fig.~\ref{fig:spin}(c)]. An absolute spin flux requires a conductivity and the conversion to angular-momentum units.

\subsection{Material parameters and experimental conditions}\label{sec:discussion}

The distinction between a driven mode and the symmetry it breaks is very important when choosing a material. In MnPS$_3$, frozen-phonon calculations identify zone-center modes that split the bands directly~\cite{Rajpurohit2026}. In translation-linked NiO, a proposed nonlinear route uses anharmonic coupling to a second mode that removes the protecting translation~\cite{Yuan2026}. The susceptibility derived here describes the direct, linear route. The single-mode resonant splitting per unit internal field is proportional to $|\Lambda^\nu_n eZ^*_{\nu,i}|/(2M_\nu\Omega_\nu\gamma_\nu)$. Density-functional perturbation theory supplies $\Omega_\nu$ and $Z^*_{\nu,i}$~\cite{Gonze1997}. Spin-polarized band calculations at opposite displacements give $\Lambda^\nu_n$ by a centered finite difference. A finite-field calculation at fixed ions gives the electronic vertex in an insulator~\cite{Souza2002}. The linewidth fixes $\gamma_\nu$ with the damping convention of Eq.~\eqref{eq:osc}. These inputs determine the splitting. A transport prediction additionally requires the doping, conductivity anisotropy, relaxation time, and field inside the sample.

Spin-resolved photoemission and transport probe different parts of the same response. On resonance the splitting is large, whereas detuning favors a net phonon-driven spin transfer. A single N\'eel domain gives a definite current sign. Opposite domains contribute with opposite signs, reducing the signal in a multidomain sample. A spin-to-charge converter could provide electrical or terahertz-emission detection~\cite{Seifert2016}. Screening favors a lightly doped semiconductor in the proposed transport geometry, and the incident field must be converted to the internal field using the optical properties of the film and substrate.

The models assume rigid collinear moments, harmonic phonons, and negligible spin-orbit coupling. Spin-orbit coupling can modify the nodes, and an appreciable change in the magnetic order would require a treatment of spin dynamics. The square and honeycomb layers establish the symmetry and phase dependence for specified couplings. Quantitative estimates for MnPS$_3$ or another candidate require its actual crystal symmetry, phonon eigenvectors, and band-resolved vertices.

\section{Conclusions}\label{sec:conclusions}

A spatially uniform polar drive can lift spin degeneracy when inversion exchanges the opposite-spin sublattices and the driven structure admits an even-in-momentum spin splitting. A surviving sublattice-exchanging translation protects the degeneracy. In the buckled square model, an infrared-active vibration produces a $d_{x^2-y^2}$ splitting that reverses each half cycle. The simulated photoemission signal retains the sign reversal even as the finite probe reduces the peak separation. In the honeycomb model, the polarization sets the orientation of the leading $d$-wave pattern through a negative half-angle relation.

The phase of the lattice response connects these spectral predictions to transport. An on-resonance pulse favors a large instantaneous splitting. An oblique pulse detuned from resonance can favor net spin transfer, because the displacement and the in-plane carrier drift then have a finite time-averaged product. The reversal with detuning and with N\'eel-domain orientation offers two experimentally distinguishable tests of this mechanism.

\begin{acknowledgments}
We thank QuasiLab and Mahameru BRIN for their minicluster and HPC facilities.
\end{acknowledgments}

\section*{Data and Code Availability}
The Python scripts and a Jupyter notebook containing the model parameters and the calculations that can be used to reproduce Figs.~\ref{fig:lattice}--\ref{fig:spin} are available at: \url{https://github.com/nurhalizal/ultrafast-altermagnetism}

\appendix
\section{Elimination of the ligand orbitals}\label{app:downfold}

In the basis $(\mathrm M_A,\mathrm M_B,\mathrm X_1,\mathrm X_2)$, write the square-layer Hamiltonian as
\begin{equation}
 \mathcal H_s=\begin{pmatrix}H_M&T\\T^\dagger&H_X\end{pmatrix},
 \qquad H_X=\mathrm{diag}(\epsilon_1,\epsilon_2),
\end{equation}
where $\epsilon_{1,2}=\epsilon_X+eE_z(u_z\pm h)$. Eliminating $\psi_X=(E-H_X)^{-1}T^\dagger\psi_M$ from the two block equations gives the exact magnetic-orbital equation~\cite{Lowdin1951}
\begin{equation}
 [H_M+T(E-H_X)^{-1}T^\dagger]\psi_M=E\psi_M .
 \label{eq:lowdin}
\end{equation}
In the lattice-periodic gauge used in the code, the signed hoppings $t_{u,l}$ of Eq.~\eqref{eq:hop} give $T_{A1}=t_u(1+e^{-ik_ya})$, $T_{A2}=t_l(1+e^{-ik_xa})$, $T_{B1}=t_u(1+e^{ik_xa})$, and $T_{B2}=t_l(1+e^{ik_ya})$. Since $|1+e^{ika}|^2=2(1+\cos ka)$, the diagonal elements are
\begin{align}
 \epsilon_A&=sJ+2g_u(1+\cos k_ya)+2g_l(1+\cos k_xa),\nonumber\\
 \epsilon_B&=-sJ+2g_u(1+\cos k_xa)+2g_l(1+\cos k_ya).
\end{align}
Their half-sum and half-difference give $\epsilon_0$ and $sJ+Qa_d$. The off-diagonal element is $(g_u+g_l-V_{MM})(1+e^{-ik_xa})(1+e^{-ik_ya})$. Absorbing its common Bloch phase into the sublattice basis gives $d_x$ in Eq.~\eqref{eq:terms}.

At X the sublattices decouple. The valence level for spin up has weight on M$_B$ and the lower ligand, while the level for spin down has weight on M$_A$ and the upper ligand. Their energies obey
\begin{equation}
 E_\up=-J+\frac{4t_l^2}{E_\up-\epsilon_2},\qquad
 E_\dn=-J+\frac{4t_u^2}{E_\dn-\epsilon_1}.
\end{equation}
In either channel, the magnetic-like root is $[\epsilon_i-J+\sqrt{(\epsilon_i+J)^2+16t_i^2}]/2$ for the parameters in Table~\ref{tab:par}. To extract its linear change, set $g(E)=t^2/(E-\epsilon_i)$, vary the structural and field parameters at fixed energy to obtain $\delta g|_E$, and then allow the eigenvalue to change. Implicit differentiation yields
\begin{equation}
 (1-4\partial_Eg)\,\delta E=4\,\delta g|_E,\qquad
 \partial_Eg=-V_{MX}^2/D^2
\end{equation}
at equilibrium. Taking the difference between the two spin channels gives Eq.~\eqref{eq:DX}, including the factor $Z_w$. Expansion of $t_{u,l}^2$ and $D_{u,l}^{-1}$ at the same equilibrium energy gives Eq.~\eqref{eq:Q}.

\section{Photoemission intensity and probe resolution}\label{app:arpes}

For independent electrons initially occupying the valence band of spin $s$, the lesser Green function is $G^<_{\alpha\beta}(t,t')=i\psi_{s\alpha}(t)\psi^*_{s\beta}(t')$ at fixed $\kk$. We neglect photoelectron final-state effects and use an orbital-diagonal probe kernel with equal diagonal weights. The intensity is then proportional to~\cite{Freericks2009}
\begin{align}
 \mathrm{Im}\sum_\alpha\int\dd t\,\dd t'\,&s(t-t_p)s(t'-t_p)
 e^{i\omega(t-t')}\nonumber\\[-2pt]
 &\times G^<_{\alpha\alpha}(\kk;t,t').
\end{align}
Each diagonal term factorizes into a Fourier amplitude times its complex conjugate, giving Eq.~\eqref{eq:arpes}. This approximation sums orbital intensities and retains coherence in time within each orbital.

With the Gaussian field envelope $s(t)=\exp[-t^2/(2\sigma_p^2)]$, the intensity envelope $s^2$ has time width $\delta t=2\sqrt{\ln2}\,\sigma_p$ at half maximum. A static level at energy $E$ gives a line proportional to $\exp[-\sigma_p^2(\hbar\omega-E)^2/\hbar^2]$, with full energy width $\delta E=2\sqrt{\ln2}\,\hbar/\sigma_p$. For $\sigma_p=30$~fs the widths are $50$~fs and $37$~meV, respectively.

\section{Spin-resolved conductivity and pulse averaging}\label{app:boltz}

For each spin in a two-dimensional layer, the relaxation-time approximation gives the sheet conductivity
\begin{equation}
 \sigma^s_{ab}=e^2\tau\int_{\mathrm{BZ}}\frac{\dd^2 k}{(2\pi)^2}\,
    v^s_a v^s_b\left(-\frac{\partial f}{\partial E}\right)_{E=E_{vs}(\kk)},
\end{equation}
where $f$ is the Fermi function and only the hole-doped valence band is included. We evaluated $\hbar v^s_a=\langle\psi_s|\partial H_s/\partial k_a|\psi_s\rangle$ on a $240\times240$ grid. For a uniform grid the integral is the grid average divided by the real-space cell area. The area, relaxation time, and other common factors cancel in $P$.

In the distorted square layer a fourfold rotation exchanges the sublattices and gives $\sigma^\up_{xx}=\sigma^\dn_{yy}$. The in-plane mirrors give $\sigma^s_{xy}=0$. Hence $\bm\sigma^\up-\bm\sigma^\dn=P\sigma_0\,\mathrm{diag}(1,-1)$ to first order in $u_z$. We define $\mathbf j_s=\mathbf j_\up-\mathbf j_\dn$ using conventional electrical currents in the two channels. For electron charge $-e$ and spin-up angular momentum $+\hbar/2$, the corresponding angular-momentum flux is $-(\hbar/2e)\mathbf j_s$. Projection of $\mathbf j_s$ along and perpendicular to an in-plane field gives the $\cos(2\psi)$ and $-\sin(2\psi)$ factors in Sec.~\ref{sec:spin}.

For harmonic fields, $\langle\mathrm{Re}(ae^{-i\omega t})\mathrm{Re}(be^{-i\omega t})\rangle=\tfrac12\mathrm{Re}(ab^*)$. Taking $a=\chi^uE_0\sin\theta$ and $b=E_0\cos\theta$ gives Eq.~\eqref{eq:rect}. For $|\omega-\Omega|,\gamma\ll\Omega$, the real response is $(eZ^*/2M\Omega)\,x/(x^2+\gamma^2)$, where $x=\Omega-\omega$. Its extrema occur at $x=\pm\gamma$ to this accuracy. For a finite pulse we use its actual temporal waveform and integrate Eq.~\eqref{eq:js}. The ratio in Fig.~\ref{fig:spin}(b) is evaluated as $\int u[E](t)E(t)\dd t/\int E^2(t)\dd t$, where $u[E]$ is the displacement driven by the unprojected waveform. The incidence factors are included when computing the current in Fig.~\ref{fig:spin}(c).


\begin{thebibliography}{45}%
\makeatletter
\providecommand \@ifxundefined [1]{%
 \@ifx{#1\undefined}
}%
\providecommand \@ifnum [1]{%
 \ifnum #1\expandafter \@firstoftwo
 \else \expandafter \@secondoftwo
 \fi
}%
\providecommand \@ifx [1]{%
 \ifx #1\expandafter \@firstoftwo
 \else \expandafter \@secondoftwo
 \fi
}%
\providecommand \natexlab [1]{#1}%
\providecommand \enquote  [1]{``#1''}%
\providecommand \bibnamefont  [1]{#1}%
\providecommand \bibfnamefont [1]{#1}%
\providecommand \citenamefont [1]{#1}%
\providecommand \href@noop [0]{\@secondoftwo}%
\providecommand \href [0]{\begingroup \@sanitize@url \@href}%
\providecommand \@href[1]{\@@startlink{#1}\@@href}%
\providecommand \@@href[1]{\endgroup#1\@@endlink}%
\providecommand \@sanitize@url [0]{\catcode `\\12\catcode `\$12\catcode `\&12\catcode `\#12\catcode `\^12\catcode `\_12\catcode `\%12\relax}%
\providecommand \@@startlink[1]{}%
\providecommand \@@endlink[0]{}%
\providecommand \url  [0]{\begingroup\@sanitize@url \@url }%
\providecommand \@url [1]{\endgroup\@href {#1}{\urlprefix }}%
\providecommand \urlprefix  [0]{URL }%
\providecommand \Eprint [0]{\href }%
\providecommand \doibase [0]{https://doi.org/}%
\providecommand \selectlanguage [0]{\@gobble}%
\providecommand \bibinfo  [0]{\@secondoftwo}%
\providecommand \bibfield  [0]{\@secondoftwo}%
\providecommand \translation [1]{[#1]}%
\providecommand \BibitemOpen [0]{}%
\providecommand \bibitemStop [0]{}%
\providecommand \bibitemNoStop [0]{.\EOS\space}%
\providecommand \EOS [0]{\spacefactor3000\relax}%
\providecommand \BibitemShut  [1]{\csname bibitem#1\endcsname}%
\let\auto@bib@innerbib\@empty
\bibitem [{\citenamefont {Shull}\ and\ \citenamefont {Smart}(1949)}]{Shull1949}%
  \BibitemOpen
  \bibfield  {author} {\bibinfo {author} {\bibfnamefont {C.~G.}\ \bibnamefont {Shull}}\ and\ \bibinfo {author} {\bibfnamefont {J.~S.}\ \bibnamefont {Smart}},\ }\bibfield  {title} {\bibinfo {title} {Detection of antiferromagnetism by neutron diffraction},\ }\href {https://doi.org/10.1103/PhysRev.76.1256.2} {\bibfield  {journal} {\bibinfo  {journal} {Phys. Rev.}\ }\textbf {\bibinfo {volume} {76}},\ \bibinfo {pages} {1256} (\bibinfo {year} {1949})}\BibitemShut {NoStop}%
\bibitem [{\citenamefont {Jungwirth}\ \emph {et~al.}(2016)\citenamefont {Jungwirth}, \citenamefont {Marti}, \citenamefont {Wadley},\ and\ \citenamefont {Wunderlich}}]{Jungwirth2016}%
  \BibitemOpen
  \bibfield  {author} {\bibinfo {author} {\bibfnamefont {T.}~\bibnamefont {Jungwirth}}, \bibinfo {author} {\bibfnamefont {X.}~\bibnamefont {Marti}}, \bibinfo {author} {\bibfnamefont {P.}~\bibnamefont {Wadley}},\ and\ \bibinfo {author} {\bibfnamefont {J.}~\bibnamefont {Wunderlich}},\ }\bibfield  {title} {\bibinfo {title} {Antiferromagnetic spintronics},\ }\href {https://doi.org/10.1038/nnano.2016.18} {\bibfield  {journal} {\bibinfo  {journal} {Nat. Nanotechnol.}\ }\textbf {\bibinfo {volume} {11}},\ \bibinfo {pages} {231} (\bibinfo {year} {2016})}\BibitemShut {NoStop}%
\bibitem [{\citenamefont {Baltz}\ \emph {et~al.}(2018)\citenamefont {Baltz}, \citenamefont {Manchon}, \citenamefont {Tsoi}, \citenamefont {Moriyama}, \citenamefont {Ono},\ and\ \citenamefont {Tserkovnyak}}]{Baltz2018}%
  \BibitemOpen
  \bibfield  {author} {\bibinfo {author} {\bibfnamefont {V.}~\bibnamefont {Baltz}}, \bibinfo {author} {\bibfnamefont {A.}~\bibnamefont {Manchon}}, \bibinfo {author} {\bibfnamefont {M.}~\bibnamefont {Tsoi}}, \bibinfo {author} {\bibfnamefont {T.}~\bibnamefont {Moriyama}}, \bibinfo {author} {\bibfnamefont {T.}~\bibnamefont {Ono}},\ and\ \bibinfo {author} {\bibfnamefont {Y.}~\bibnamefont {Tserkovnyak}},\ }\bibfield  {title} {\bibinfo {title} {Antiferromagnetic spintronics},\ }\href {https://doi.org/10.1103/RevModPhys.90.015005} {\bibfield  {journal} {\bibinfo  {journal} {Rev. Mod. Phys.}\ }\textbf {\bibinfo {volume} {90}},\ \bibinfo {pages} {015005} (\bibinfo {year} {2018})}\BibitemShut {NoStop}%
\bibitem [{\citenamefont {Wadley}\ \emph {et~al.}(2016)\citenamefont {Wadley}, \citenamefont {Howells}, \citenamefont {{\v{Z}}elezn{\'{y}}}, \citenamefont {Andrews}, \citenamefont {Hills}, \citenamefont {Campion}, \citenamefont {Nov{\'{a}}k}, \citenamefont {Olejn{\'{i}}k}, \citenamefont {Maccherozzi}, \citenamefont {Dhesi}, \citenamefont {Martin}, \citenamefont {Wagner}, \citenamefont {Wunderlich}, \citenamefont {Freimuth}, \citenamefont {Mokrousov}, \citenamefont {Kune{\v{s}}}, \citenamefont {Chauhan}, \citenamefont {Grzybowski}, \citenamefont {Rushforth}, \citenamefont {Edmonds}, \citenamefont {Gallagher},\ and\ \citenamefont {Jungwirth}}]{Wadley2016}%
  \BibitemOpen
  \bibfield  {author} {\bibinfo {author} {\bibfnamefont {P.}~\bibnamefont {Wadley}}, \bibinfo {author} {\bibfnamefont {B.}~\bibnamefont {Howells}}, \bibinfo {author} {\bibfnamefont {J.}~\bibnamefont {{\v{Z}}elezn{\'{y}}}}, \bibinfo {author} {\bibfnamefont {C.}~\bibnamefont {Andrews}}, \bibinfo {author} {\bibfnamefont {V.}~\bibnamefont {Hills}}, \bibinfo {author} {\bibfnamefont {R.~P.}\ \bibnamefont {Campion}}, \bibinfo {author} {\bibfnamefont {V.}~\bibnamefont {Nov{\'{a}}k}}, \bibinfo {author} {\bibfnamefont {K.}~\bibnamefont {Olejn{\'{i}}k}}, \bibinfo {author} {\bibfnamefont {F.}~\bibnamefont {Maccherozzi}}, \bibinfo {author} {\bibfnamefont {S.~S.}\ \bibnamefont {Dhesi}}, \bibinfo {author} {\bibfnamefont {S.~Y.}\ \bibnamefont {Martin}}, \bibinfo {author} {\bibfnamefont {T.}~\bibnamefont {Wagner}}, \bibinfo {author} {\bibfnamefont {J.}~\bibnamefont {Wunderlich}}, \bibinfo {author} {\bibfnamefont {F.}~\bibnamefont {Freimuth}}, \bibinfo {author} {\bibfnamefont {Y.}~\bibnamefont {Mokrousov}}, \bibinfo {author}
  {\bibfnamefont {J.}~\bibnamefont {Kune{\v{s}}}}, \bibinfo {author} {\bibfnamefont {J.~S.}\ \bibnamefont {Chauhan}}, \bibinfo {author} {\bibfnamefont {M.~J.}\ \bibnamefont {Grzybowski}}, \bibinfo {author} {\bibfnamefont {A.~W.}\ \bibnamefont {Rushforth}}, \bibinfo {author} {\bibfnamefont {K.~W.}\ \bibnamefont {Edmonds}}, \bibinfo {author} {\bibfnamefont {B.~L.}\ \bibnamefont {Gallagher}},\ and\ \bibinfo {author} {\bibfnamefont {T.}~\bibnamefont {Jungwirth}},\ }\bibfield  {title} {\bibinfo {title} {Electrical switching of an antiferromagnet},\ }\href {https://doi.org/10.1126/science.aab1031} {\bibfield  {journal} {\bibinfo  {journal} {Science}\ }\textbf {\bibinfo {volume} {351}},\ \bibinfo {pages} {587} (\bibinfo {year} {2016})}\BibitemShut {NoStop}%
\bibitem [{\citenamefont {Hayami}\ \emph {et~al.}(2019)\citenamefont {Hayami}, \citenamefont {Yanagi},\ and\ \citenamefont {Kusunose}}]{Hayami2019}%
  \BibitemOpen
  \bibfield  {author} {\bibinfo {author} {\bibfnamefont {S.}~\bibnamefont {Hayami}}, \bibinfo {author} {\bibfnamefont {Y.}~\bibnamefont {Yanagi}},\ and\ \bibinfo {author} {\bibfnamefont {H.}~\bibnamefont {Kusunose}},\ }\bibfield  {title} {\bibinfo {title} {Momentum-dependent spin splitting by collinear antiferromagnetic ordering},\ }\href {https://doi.org/10.7566/JPSJ.88.123702} {\bibfield  {journal} {\bibinfo  {journal} {J. Phys. Soc. Jpn.}\ }\textbf {\bibinfo {volume} {88}},\ \bibinfo {pages} {123702} (\bibinfo {year} {2019})}\BibitemShut {NoStop}%
\bibitem [{\citenamefont {Yuan}\ \emph {et~al.}(2020)\citenamefont {Yuan}, \citenamefont {Wang}, \citenamefont {Luo}, \citenamefont {Rashba},\ and\ \citenamefont {Zunger}}]{Yuan2020}%
  \BibitemOpen
  \bibfield  {author} {\bibinfo {author} {\bibfnamefont {L.-D.}\ \bibnamefont {Yuan}}, \bibinfo {author} {\bibfnamefont {Z.}~\bibnamefont {Wang}}, \bibinfo {author} {\bibfnamefont {J.-W.}\ \bibnamefont {Luo}}, \bibinfo {author} {\bibfnamefont {E.~I.}\ \bibnamefont {Rashba}},\ and\ \bibinfo {author} {\bibfnamefont {A.}~\bibnamefont {Zunger}},\ }\bibfield  {title} {\bibinfo {title} {Giant momentum-dependent spin splitting in centrosymmetric low-{$Z$} antiferromagnets},\ }\href {https://doi.org/10.1103/PhysRevB.102.014422} {\bibfield  {journal} {\bibinfo  {journal} {Phys. Rev. B}\ }\textbf {\bibinfo {volume} {102}},\ \bibinfo {pages} {014422} (\bibinfo {year} {2020})}\BibitemShut {NoStop}%
\bibitem [{\citenamefont {{\v{S}}mejkal}\ \emph {et~al.}(2022{\natexlab{a}})\citenamefont {{\v{S}}mejkal}, \citenamefont {Sinova},\ and\ \citenamefont {Jungwirth}}]{Smejkal2022a}%
  \BibitemOpen
  \bibfield  {author} {\bibinfo {author} {\bibfnamefont {L.}~\bibnamefont {{\v{S}}mejkal}}, \bibinfo {author} {\bibfnamefont {J.}~\bibnamefont {Sinova}},\ and\ \bibinfo {author} {\bibfnamefont {T.}~\bibnamefont {Jungwirth}},\ }\bibfield  {title} {\bibinfo {title} {Beyond conventional ferromagnetism and antiferromagnetism: A phase with nonrelativistic spin and crystal rotation symmetry},\ }\href {https://doi.org/10.1103/PhysRevX.12.031042} {\bibfield  {journal} {\bibinfo  {journal} {Phys. Rev. X}\ }\textbf {\bibinfo {volume} {12}},\ \bibinfo {pages} {031042} (\bibinfo {year} {2022}{\natexlab{a}})}\BibitemShut {NoStop}%
\bibitem [{\citenamefont {{\v{S}}mejkal}\ \emph {et~al.}(2022{\natexlab{b}})\citenamefont {{\v{S}}mejkal}, \citenamefont {Sinova},\ and\ \citenamefont {Jungwirth}}]{Smejkal2022b}%
  \BibitemOpen
  \bibfield  {author} {\bibinfo {author} {\bibfnamefont {L.}~\bibnamefont {{\v{S}}mejkal}}, \bibinfo {author} {\bibfnamefont {J.}~\bibnamefont {Sinova}},\ and\ \bibinfo {author} {\bibfnamefont {T.}~\bibnamefont {Jungwirth}},\ }\bibfield  {title} {\bibinfo {title} {Emerging research landscape of altermagnetism},\ }\href {https://doi.org/10.1103/PhysRevX.12.040501} {\bibfield  {journal} {\bibinfo  {journal} {Phys. Rev. X}\ }\textbf {\bibinfo {volume} {12}},\ \bibinfo {pages} {040501} (\bibinfo {year} {2022}{\natexlab{b}})}\BibitemShut {NoStop}%
\bibitem [{\citenamefont {Krempask{\'{y}}}\ \emph {et~al.}(2024)\citenamefont {Krempask{\'{y}}}, \citenamefont {{\v{S}}mejkal}, \citenamefont {D'Souza}, \citenamefont {Hajlaoui}, \citenamefont {Springholz}, \citenamefont {Uhl{\'{i}}{\v{r}}ov{\'{a}}}, \citenamefont {Alarab}, \citenamefont {Constantinou}, \citenamefont {Strocov}, \citenamefont {Usanov}, \citenamefont {Pudelko}, \citenamefont {Gonz{\'{a}}lez-Hern{\'{a}}ndez}, \citenamefont {Hellenes}, \citenamefont {Jansa}, \citenamefont {Reichlov{\'{a}}}, \citenamefont {{\v{S}}ob{\'{a}}{\v{n}}}, \citenamefont {Gonzalez~Betancourt}, \citenamefont {Wadley}, \citenamefont {Sinova}, \citenamefont {Kriegner}, \citenamefont {Min{\'{a}}r}, \citenamefont {Dil},\ and\ \citenamefont {Jungwirth}}]{Krempasky2024}%
  \BibitemOpen
  \bibfield  {author} {\bibinfo {author} {\bibfnamefont {J.}~\bibnamefont {Krempask{\'{y}}}}, \bibinfo {author} {\bibfnamefont {L.}~\bibnamefont {{\v{S}}mejkal}}, \bibinfo {author} {\bibfnamefont {S.~W.}\ \bibnamefont {D'Souza}}, \bibinfo {author} {\bibfnamefont {M.}~\bibnamefont {Hajlaoui}}, \bibinfo {author} {\bibfnamefont {G.}~\bibnamefont {Springholz}}, \bibinfo {author} {\bibfnamefont {K.}~\bibnamefont {Uhl{\'{i}}{\v{r}}ov{\'{a}}}}, \bibinfo {author} {\bibfnamefont {F.}~\bibnamefont {Alarab}}, \bibinfo {author} {\bibfnamefont {P.~C.}\ \bibnamefont {Constantinou}}, \bibinfo {author} {\bibfnamefont {V.}~\bibnamefont {Strocov}}, \bibinfo {author} {\bibfnamefont {D.}~\bibnamefont {Usanov}}, \bibinfo {author} {\bibfnamefont {W.~R.}\ \bibnamefont {Pudelko}}, \bibinfo {author} {\bibfnamefont {R.}~\bibnamefont {Gonz{\'{a}}lez-Hern{\'{a}}ndez}}, \bibinfo {author} {\bibfnamefont {A.~B.}\ \bibnamefont {Hellenes}}, \bibinfo {author} {\bibfnamefont {Z.}~\bibnamefont {Jansa}}, \bibinfo {author} {\bibfnamefont
  {H.}~\bibnamefont {Reichlov{\'{a}}}}, \bibinfo {author} {\bibfnamefont {Z.}~\bibnamefont {{\v{S}}ob{\'{a}}{\v{n}}}}, \bibinfo {author} {\bibfnamefont {R.~D.}\ \bibnamefont {Gonzalez~Betancourt}}, \bibinfo {author} {\bibfnamefont {P.}~\bibnamefont {Wadley}}, \bibinfo {author} {\bibfnamefont {J.}~\bibnamefont {Sinova}}, \bibinfo {author} {\bibfnamefont {D.}~\bibnamefont {Kriegner}}, \bibinfo {author} {\bibfnamefont {J.}~\bibnamefont {Min{\'{a}}r}}, \bibinfo {author} {\bibfnamefont {J.~H.}\ \bibnamefont {Dil}},\ and\ \bibinfo {author} {\bibfnamefont {T.}~\bibnamefont {Jungwirth}},\ }\bibfield  {title} {\bibinfo {title} {Altermagnetic lifting of {Kramers} spin degeneracy},\ }\href {https://doi.org/10.1038/s41586-023-06907-7} {\bibfield  {journal} {\bibinfo  {journal} {Nature}\ }\textbf {\bibinfo {volume} {626}},\ \bibinfo {pages} {517} (\bibinfo {year} {2024})}\BibitemShut {NoStop}%
\bibitem [{\citenamefont {Lee}\ \emph {et~al.}(2024)\citenamefont {Lee}, \citenamefont {Lee}, \citenamefont {Jung}, \citenamefont {Jung}, \citenamefont {Kim}, \citenamefont {Lee}, \citenamefont {Seok}, \citenamefont {Kim}, \citenamefont {Park}, \citenamefont {{\v{S}}mejkal}, \citenamefont {Kang},\ and\ \citenamefont {Kim}}]{Lee2024}%
  \BibitemOpen
  \bibfield  {author} {\bibinfo {author} {\bibfnamefont {S.}~\bibnamefont {Lee}}, \bibinfo {author} {\bibfnamefont {S.}~\bibnamefont {Lee}}, \bibinfo {author} {\bibfnamefont {S.}~\bibnamefont {Jung}}, \bibinfo {author} {\bibfnamefont {J.}~\bibnamefont {Jung}}, \bibinfo {author} {\bibfnamefont {D.}~\bibnamefont {Kim}}, \bibinfo {author} {\bibfnamefont {Y.}~\bibnamefont {Lee}}, \bibinfo {author} {\bibfnamefont {B.}~\bibnamefont {Seok}}, \bibinfo {author} {\bibfnamefont {J.}~\bibnamefont {Kim}}, \bibinfo {author} {\bibfnamefont {B.~G.}\ \bibnamefont {Park}}, \bibinfo {author} {\bibfnamefont {L.}~\bibnamefont {{\v{S}}mejkal}}, \bibinfo {author} {\bibfnamefont {C.-J.}\ \bibnamefont {Kang}},\ and\ \bibinfo {author} {\bibfnamefont {C.}~\bibnamefont {Kim}},\ }\bibfield  {title} {\bibinfo {title} {Broken {Kramers} degeneracy in altermagnetic {MnTe}},\ }\href {https://doi.org/10.1103/PhysRevLett.132.036702} {\bibfield  {journal} {\bibinfo  {journal} {Phys. Rev. Lett.}\ }\textbf {\bibinfo {volume} {132}},\ \bibinfo
  {pages} {036702} (\bibinfo {year} {2024})}\BibitemShut {NoStop}%
\bibitem [{\citenamefont {Reimers}\ \emph {et~al.}(2024)\citenamefont {Reimers}, \citenamefont {Odenbreit}, \citenamefont {{\v{S}}mejkal}, \citenamefont {Strocov}, \citenamefont {Constantinou}, \citenamefont {Hellenes}, \citenamefont {Jaeschke~Ubiergo}, \citenamefont {Campos}, \citenamefont {Bharadwaj}, \citenamefont {Chakraborty}, \citenamefont {Denneulin}, \citenamefont {Shi}, \citenamefont {Dunin-Borkowski}, \citenamefont {Das}, \citenamefont {Kl{\"{a}}ui}, \citenamefont {Sinova},\ and\ \citenamefont {Jourdan}}]{Reimers2024}%
  \BibitemOpen
  \bibfield  {author} {\bibinfo {author} {\bibfnamefont {S.}~\bibnamefont {Reimers}}, \bibinfo {author} {\bibfnamefont {L.}~\bibnamefont {Odenbreit}}, \bibinfo {author} {\bibfnamefont {L.}~\bibnamefont {{\v{S}}mejkal}}, \bibinfo {author} {\bibfnamefont {V.~N.}\ \bibnamefont {Strocov}}, \bibinfo {author} {\bibfnamefont {P.}~\bibnamefont {Constantinou}}, \bibinfo {author} {\bibfnamefont {A.~B.}\ \bibnamefont {Hellenes}}, \bibinfo {author} {\bibfnamefont {R.}~\bibnamefont {Jaeschke~Ubiergo}}, \bibinfo {author} {\bibfnamefont {W.~H.}\ \bibnamefont {Campos}}, \bibinfo {author} {\bibfnamefont {V.~K.}\ \bibnamefont {Bharadwaj}}, \bibinfo {author} {\bibfnamefont {A.}~\bibnamefont {Chakraborty}}, \bibinfo {author} {\bibfnamefont {T.}~\bibnamefont {Denneulin}}, \bibinfo {author} {\bibfnamefont {W.}~\bibnamefont {Shi}}, \bibinfo {author} {\bibfnamefont {R.~E.}\ \bibnamefont {Dunin-Borkowski}}, \bibinfo {author} {\bibfnamefont {S.}~\bibnamefont {Das}}, \bibinfo {author} {\bibfnamefont {M.}~\bibnamefont {Kl{\"{a}}ui}},
  \bibinfo {author} {\bibfnamefont {J.}~\bibnamefont {Sinova}},\ and\ \bibinfo {author} {\bibfnamefont {M.}~\bibnamefont {Jourdan}},\ }\bibfield  {title} {\bibinfo {title} {Direct observation of altermagnetic band splitting in {CrSb} thin films},\ }\href {https://doi.org/10.1038/s41467-024-46476-5} {\bibfield  {journal} {\bibinfo  {journal} {Nat. Commun.}\ }\textbf {\bibinfo {volume} {15}},\ \bibinfo {pages} {2116} (\bibinfo {year} {2024})}\BibitemShut {NoStop}%
\bibitem [{\citenamefont {Jiang}\ \emph {et~al.}(2025)\citenamefont {Jiang}, \citenamefont {Hu}, \citenamefont {Bai}, \citenamefont {Song}, \citenamefont {Mu}, \citenamefont {Qu}, \citenamefont {Li}, \citenamefont {Zhu}, \citenamefont {Pi}, \citenamefont {Wei}, \citenamefont {Sun}, \citenamefont {Huang}, \citenamefont {Zheng}, \citenamefont {Peng}, \citenamefont {He}, \citenamefont {Li}, \citenamefont {Luo}, \citenamefont {Li}, \citenamefont {Chen}, \citenamefont {Li}, \citenamefont {Weng},\ and\ \citenamefont {Qian}}]{Jiang2025}%
  \BibitemOpen
  \bibfield  {author} {\bibinfo {author} {\bibfnamefont {B.}~\bibnamefont {Jiang}}, \bibinfo {author} {\bibfnamefont {M.}~\bibnamefont {Hu}}, \bibinfo {author} {\bibfnamefont {J.}~\bibnamefont {Bai}}, \bibinfo {author} {\bibfnamefont {Z.}~\bibnamefont {Song}}, \bibinfo {author} {\bibfnamefont {C.}~\bibnamefont {Mu}}, \bibinfo {author} {\bibfnamefont {G.}~\bibnamefont {Qu}}, \bibinfo {author} {\bibfnamefont {W.}~\bibnamefont {Li}}, \bibinfo {author} {\bibfnamefont {W.}~\bibnamefont {Zhu}}, \bibinfo {author} {\bibfnamefont {H.}~\bibnamefont {Pi}}, \bibinfo {author} {\bibfnamefont {Z.}~\bibnamefont {Wei}}, \bibinfo {author} {\bibfnamefont {Y.-J.}\ \bibnamefont {Sun}}, \bibinfo {author} {\bibfnamefont {Y.}~\bibnamefont {Huang}}, \bibinfo {author} {\bibfnamefont {X.}~\bibnamefont {Zheng}}, \bibinfo {author} {\bibfnamefont {Y.}~\bibnamefont {Peng}}, \bibinfo {author} {\bibfnamefont {L.}~\bibnamefont {He}}, \bibinfo {author} {\bibfnamefont {S.}~\bibnamefont {Li}}, \bibinfo {author} {\bibfnamefont {J.}~\bibnamefont
  {Luo}}, \bibinfo {author} {\bibfnamefont {Z.}~\bibnamefont {Li}}, \bibinfo {author} {\bibfnamefont {G.}~\bibnamefont {Chen}}, \bibinfo {author} {\bibfnamefont {H.}~\bibnamefont {Li}}, \bibinfo {author} {\bibfnamefont {H.}~\bibnamefont {Weng}},\ and\ \bibinfo {author} {\bibfnamefont {T.}~\bibnamefont {Qian}},\ }\bibfield  {title} {\bibinfo {title} {A metallic room-temperature {$d$}-wave altermagnet},\ }\href {https://doi.org/10.1038/s41567-025-02822-y} {\bibfield  {journal} {\bibinfo  {journal} {Nat. Phys.}\ }\textbf {\bibinfo {volume} {21}},\ \bibinfo {pages} {754} (\bibinfo {year} {2025})}\BibitemShut {NoStop}%
\bibitem [{\citenamefont {Zhang}\ \emph {et~al.}(2025)\citenamefont {Zhang}, \citenamefont {Cheng}, \citenamefont {Yin}, \citenamefont {Liu}, \citenamefont {Deng}, \citenamefont {Qiao}, \citenamefont {Shi}, \citenamefont {Zhang}, \citenamefont {Lin}, \citenamefont {Liu}, \citenamefont {Ye}, \citenamefont {Huang}, \citenamefont {Meng}, \citenamefont {Zhang}, \citenamefont {Okuda}, \citenamefont {Shimada}, \citenamefont {Cui}, \citenamefont {Zhao}, \citenamefont {Cao}, \citenamefont {Qiao}, \citenamefont {Liu},\ and\ \citenamefont {Chen}}]{Zhang2025}%
  \BibitemOpen
  \bibfield  {author} {\bibinfo {author} {\bibfnamefont {F.}~\bibnamefont {Zhang}}, \bibinfo {author} {\bibfnamefont {X.}~\bibnamefont {Cheng}}, \bibinfo {author} {\bibfnamefont {Z.}~\bibnamefont {Yin}}, \bibinfo {author} {\bibfnamefont {C.}~\bibnamefont {Liu}}, \bibinfo {author} {\bibfnamefont {L.}~\bibnamefont {Deng}}, \bibinfo {author} {\bibfnamefont {Y.}~\bibnamefont {Qiao}}, \bibinfo {author} {\bibfnamefont {Z.}~\bibnamefont {Shi}}, \bibinfo {author} {\bibfnamefont {S.}~\bibnamefont {Zhang}}, \bibinfo {author} {\bibfnamefont {J.}~\bibnamefont {Lin}}, \bibinfo {author} {\bibfnamefont {Z.}~\bibnamefont {Liu}}, \bibinfo {author} {\bibfnamefont {M.}~\bibnamefont {Ye}}, \bibinfo {author} {\bibfnamefont {Y.}~\bibnamefont {Huang}}, \bibinfo {author} {\bibfnamefont {X.}~\bibnamefont {Meng}}, \bibinfo {author} {\bibfnamefont {C.}~\bibnamefont {Zhang}}, \bibinfo {author} {\bibfnamefont {T.}~\bibnamefont {Okuda}}, \bibinfo {author} {\bibfnamefont {K.}~\bibnamefont {Shimada}}, \bibinfo {author} {\bibfnamefont
  {S.}~\bibnamefont {Cui}}, \bibinfo {author} {\bibfnamefont {Y.}~\bibnamefont {Zhao}}, \bibinfo {author} {\bibfnamefont {G.-H.}\ \bibnamefont {Cao}}, \bibinfo {author} {\bibfnamefont {S.}~\bibnamefont {Qiao}}, \bibinfo {author} {\bibfnamefont {J.}~\bibnamefont {Liu}},\ and\ \bibinfo {author} {\bibfnamefont {C.}~\bibnamefont {Chen}},\ }\bibfield  {title} {\bibinfo {title} {Crystal-symmetry-paired spin--valley locking in a layered room-temperature metallic altermagnet candidate},\ }\href {https://doi.org/10.1038/s41567-025-02864-2} {\bibfield  {journal} {\bibinfo  {journal} {Nat. Phys.}\ }\textbf {\bibinfo {volume} {21}},\ \bibinfo {pages} {760} (\bibinfo {year} {2025})}\BibitemShut {NoStop}%
\bibitem [{\citenamefont {Gonz{\'{a}}lez-Hern{\'{a}}ndez}\ \emph {et~al.}(2021)\citenamefont {Gonz{\'{a}}lez-Hern{\'{a}}ndez}, \citenamefont {{\v{S}}mejkal}, \citenamefont {V{\'{y}}born{\'{y}}}, \citenamefont {Yahagi}, \citenamefont {Sinova}, \citenamefont {Jungwirth},\ and\ \citenamefont {{\v{Z}}elezn{\'{y}}}}]{Gonzalez2021}%
  \BibitemOpen
  \bibfield  {author} {\bibinfo {author} {\bibfnamefont {R.}~\bibnamefont {Gonz{\'{a}}lez-Hern{\'{a}}ndez}}, \bibinfo {author} {\bibfnamefont {L.}~\bibnamefont {{\v{S}}mejkal}}, \bibinfo {author} {\bibfnamefont {K.}~\bibnamefont {V{\'{y}}born{\'{y}}}}, \bibinfo {author} {\bibfnamefont {Y.}~\bibnamefont {Yahagi}}, \bibinfo {author} {\bibfnamefont {J.}~\bibnamefont {Sinova}}, \bibinfo {author} {\bibfnamefont {T.}~\bibnamefont {Jungwirth}},\ and\ \bibinfo {author} {\bibfnamefont {J.}~\bibnamefont {{\v{Z}}elezn{\'{y}}}},\ }\bibfield  {title} {\bibinfo {title} {Efficient electrical spin splitter based on nonrelativistic collinear antiferromagnetism},\ }\href {https://doi.org/10.1103/PhysRevLett.126.127701} {\bibfield  {journal} {\bibinfo  {journal} {Phys. Rev. Lett.}\ }\textbf {\bibinfo {volume} {126}},\ \bibinfo {pages} {127701} (\bibinfo {year} {2021})}\BibitemShut {NoStop}%
\bibitem [{\citenamefont {Bai}\ \emph {et~al.}(2022)\citenamefont {Bai}, \citenamefont {Han}, \citenamefont {Feng}, \citenamefont {Zhou}, \citenamefont {Su}, \citenamefont {Wang}, \citenamefont {Liao}, \citenamefont {Zhu}, \citenamefont {Chen}, \citenamefont {Pan}, \citenamefont {Fan},\ and\ \citenamefont {Song}}]{Bai2022}%
  \BibitemOpen
  \bibfield  {author} {\bibinfo {author} {\bibfnamefont {H.}~\bibnamefont {Bai}}, \bibinfo {author} {\bibfnamefont {L.}~\bibnamefont {Han}}, \bibinfo {author} {\bibfnamefont {X.~Y.}\ \bibnamefont {Feng}}, \bibinfo {author} {\bibfnamefont {Y.~J.}\ \bibnamefont {Zhou}}, \bibinfo {author} {\bibfnamefont {R.~X.}\ \bibnamefont {Su}}, \bibinfo {author} {\bibfnamefont {Q.}~\bibnamefont {Wang}}, \bibinfo {author} {\bibfnamefont {L.~Y.}\ \bibnamefont {Liao}}, \bibinfo {author} {\bibfnamefont {W.~X.}\ \bibnamefont {Zhu}}, \bibinfo {author} {\bibfnamefont {X.~Z.}\ \bibnamefont {Chen}}, \bibinfo {author} {\bibfnamefont {F.}~\bibnamefont {Pan}}, \bibinfo {author} {\bibfnamefont {X.~L.}\ \bibnamefont {Fan}},\ and\ \bibinfo {author} {\bibfnamefont {C.}~\bibnamefont {Song}},\ }\bibfield  {title} {\bibinfo {title} {Observation of spin splitting torque in a collinear antiferromagnet {RuO$_2$}},\ }\href {https://doi.org/10.1103/PhysRevLett.128.197202} {\bibfield  {journal} {\bibinfo  {journal} {Phys. Rev. Lett.}\ }\textbf
  {\bibinfo {volume} {128}},\ \bibinfo {pages} {197202} (\bibinfo {year} {2022})}\BibitemShut {NoStop}%
\bibitem [{\citenamefont {Mazin}\ \emph {et~al.}(2023)\citenamefont {Mazin}, \citenamefont {Gonz{\'{a}}lez-Hern{\'{a}}ndez},\ and\ \citenamefont {{\v{S}}mejkal}}]{Mazin2023}%
  \BibitemOpen
  \bibfield  {author} {\bibinfo {author} {\bibfnamefont {I.}~\bibnamefont {Mazin}}, \bibinfo {author} {\bibfnamefont {R.}~\bibnamefont {Gonz{\'{a}}lez-Hern{\'{a}}ndez}},\ and\ \bibinfo {author} {\bibfnamefont {L.}~\bibnamefont {{\v{S}}mejkal}},\ }\href {https://doi.org/10.48550/arXiv.2309.02355} {\bibinfo {title} {Induced monolayer altermagnetism in {MnP(S,Se)$_3$} and {FeSe}}} (\bibinfo {year} {2023}),\ \Eprint {https://arxiv.org/abs/2309.02355} {arXiv:2309.02355 [cond-mat.mes-hall]} \BibitemShut {NoStop}%
\bibitem [{\citenamefont {{\v{S}}mejkal}(2024)}]{Smejkal2024}%
  \BibitemOpen
  \bibfield  {author} {\bibinfo {author} {\bibfnamefont {L.}~\bibnamefont {{\v{S}}mejkal}},\ }\href {https://doi.org/10.48550/arXiv.2411.19928} {\bibinfo {title} {Altermagnetic multiferroics and altermagnetoelectric effect}} (\bibinfo {year} {2024}),\ \Eprint {https://arxiv.org/abs/2411.19928} {arXiv:2411.19928 [cond-mat.mtrl-sci]} \BibitemShut {NoStop}%
\bibitem [{\citenamefont {Duan}\ \emph {et~al.}(2025)\citenamefont {Duan}, \citenamefont {Zhang}, \citenamefont {Zhu}, \citenamefont {Liu}, \citenamefont {Zhang}, \citenamefont {{\v{Z}}uti{\'{c}}},\ and\ \citenamefont {Zhou}}]{Duan2025}%
  \BibitemOpen
  \bibfield  {author} {\bibinfo {author} {\bibfnamefont {X.}~\bibnamefont {Duan}}, \bibinfo {author} {\bibfnamefont {J.}~\bibnamefont {Zhang}}, \bibinfo {author} {\bibfnamefont {Z.}~\bibnamefont {Zhu}}, \bibinfo {author} {\bibfnamefont {Y.}~\bibnamefont {Liu}}, \bibinfo {author} {\bibfnamefont {Z.}~\bibnamefont {Zhang}}, \bibinfo {author} {\bibfnamefont {I.}~\bibnamefont {{\v{Z}}uti{\'{c}}}},\ and\ \bibinfo {author} {\bibfnamefont {T.}~\bibnamefont {Zhou}},\ }\bibfield  {title} {\bibinfo {title} {Antiferroelectric altermagnets: Antiferroelectricity alters magnets},\ }\href {https://doi.org/10.1103/PhysRevLett.134.106801} {\bibfield  {journal} {\bibinfo  {journal} {Phys. Rev. Lett.}\ }\textbf {\bibinfo {volume} {134}},\ \bibinfo {pages} {106801} (\bibinfo {year} {2025})}\BibitemShut {NoStop}%
\bibitem [{\citenamefont {Gu}\ \emph {et~al.}(2025)\citenamefont {Gu}, \citenamefont {Liu}, \citenamefont {Zhu}, \citenamefont {Yananose}, \citenamefont {Chen}, \citenamefont {Hu}, \citenamefont {Stroppa},\ and\ \citenamefont {Liu}}]{Gu2025}%
  \BibitemOpen
  \bibfield  {author} {\bibinfo {author} {\bibfnamefont {M.}~\bibnamefont {Gu}}, \bibinfo {author} {\bibfnamefont {Y.}~\bibnamefont {Liu}}, \bibinfo {author} {\bibfnamefont {H.}~\bibnamefont {Zhu}}, \bibinfo {author} {\bibfnamefont {K.}~\bibnamefont {Yananose}}, \bibinfo {author} {\bibfnamefont {X.}~\bibnamefont {Chen}}, \bibinfo {author} {\bibfnamefont {Y.}~\bibnamefont {Hu}}, \bibinfo {author} {\bibfnamefont {A.}~\bibnamefont {Stroppa}},\ and\ \bibinfo {author} {\bibfnamefont {Q.}~\bibnamefont {Liu}},\ }\bibfield  {title} {\bibinfo {title} {Ferroelectric switchable altermagnetism},\ }\href {https://doi.org/10.1103/PhysRevLett.134.106802} {\bibfield  {journal} {\bibinfo  {journal} {Phys. Rev. Lett.}\ }\textbf {\bibinfo {volume} {134}},\ \bibinfo {pages} {106802} (\bibinfo {year} {2025})}\BibitemShut {NoStop}%
\bibitem [{\citenamefont {Huang}\ \emph {et~al.}(2026)\citenamefont {Huang}, \citenamefont {Qin}, \citenamefont {Zhan}, \citenamefont {Xu}, \citenamefont {Ma},\ and\ \citenamefont {Wang}}]{Huang2026}%
  \BibitemOpen
  \bibfield  {author} {\bibinfo {author} {\bibfnamefont {S.}~\bibnamefont {Huang}}, \bibinfo {author} {\bibfnamefont {Z.}~\bibnamefont {Qin}}, \bibinfo {author} {\bibfnamefont {F.}~\bibnamefont {Zhan}}, \bibinfo {author} {\bibfnamefont {D.-H.}\ \bibnamefont {Xu}}, \bibinfo {author} {\bibfnamefont {D.-S.}\ \bibnamefont {Ma}},\ and\ \bibinfo {author} {\bibfnamefont {R.}~\bibnamefont {Wang}},\ }\bibfield  {title} {\bibinfo {title} {Light-induced odd-parity magnetism in conventional antiferromagnetism},\ }\href {https://doi.org/10.1103/9346-9jpf} {\bibfield  {journal} {\bibinfo  {journal} {Phys. Rev. Lett.}\ }\textbf {\bibinfo {volume} {136}},\ \bibinfo {pages} {126703} (\bibinfo {year} {2026})}\BibitemShut {NoStop}%
\bibitem [{\citenamefont {Zhu}\ \emph {et~al.}(2026)\citenamefont {Zhu}, \citenamefont {Zhou}, \citenamefont {Wang}, \citenamefont {Wei},\ and\ \citenamefont {Ruan}}]{Zhu2026}%
  \BibitemOpen
  \bibfield  {author} {\bibinfo {author} {\bibfnamefont {T.}~\bibnamefont {Zhu}}, \bibinfo {author} {\bibfnamefont {D.}~\bibnamefont {Zhou}}, \bibinfo {author} {\bibfnamefont {H.}~\bibnamefont {Wang}}, \bibinfo {author} {\bibfnamefont {S.-H.}\ \bibnamefont {Wei}},\ and\ \bibinfo {author} {\bibfnamefont {J.}~\bibnamefont {Ruan}},\ }\bibfield  {title} {\bibinfo {title} {Floquet odd-parity collinear magnets},\ }\href {https://doi.org/10.1103/7ywb-ml2q} {\bibfield  {journal} {\bibinfo  {journal} {Phys. Rev. Lett.}\ }\textbf {\bibinfo {volume} {136}},\ \bibinfo {pages} {126704} (\bibinfo {year} {2026})}\BibitemShut {NoStop}%
\bibitem [{\citenamefont {Li}\ \emph {et~al.}(2026)\citenamefont {Li}, \citenamefont {Shao},\ and\ \citenamefont {Kovalev}}]{Li2026}%
  \BibitemOpen
  \bibfield  {author} {\bibinfo {author} {\bibfnamefont {B.}~\bibnamefont {Li}}, \bibinfo {author} {\bibfnamefont {D.-F.}\ \bibnamefont {Shao}},\ and\ \bibinfo {author} {\bibfnamefont {A.~A.}\ \bibnamefont {Kovalev}},\ }\bibfield  {title} {\bibinfo {title} {Floquet spin splitting and spin generation in antiferromagnets},\ }\href {https://doi.org/10.1103/xzm1-l6yf} {\bibfield  {journal} {\bibinfo  {journal} {Phys. Rev. Lett.}\ }\textbf {\bibinfo {volume} {136}},\ \bibinfo {pages} {166701} (\bibinfo {year} {2026})}\BibitemShut {NoStop}%
\bibitem [{\citenamefont {Rajpurohit}\ \emph {et~al.}(2026)\citenamefont {Rajpurohit}, \citenamefont {Yarmohammadi}, \citenamefont {Haque}, \citenamefont {Heinz}, \citenamefont {Lindenberg},\ and\ \citenamefont {Ogitsu}}]{Rajpurohit2026}%
  \BibitemOpen
  \bibfield  {author} {\bibinfo {author} {\bibfnamefont {S.}~\bibnamefont {Rajpurohit}}, \bibinfo {author} {\bibfnamefont {M.}~\bibnamefont {Yarmohammadi}}, \bibinfo {author} {\bibfnamefont {S.~R.~U.}\ \bibnamefont {Haque}}, \bibinfo {author} {\bibfnamefont {T.~F.}\ \bibnamefont {Heinz}}, \bibinfo {author} {\bibfnamefont {A.~M.}\ \bibnamefont {Lindenberg}},\ and\ \bibinfo {author} {\bibfnamefont {T.}~\bibnamefont {Ogitsu}},\ }\href {https://doi.org/10.48550/arXiv.2609.01844} {\bibinfo {title} {Symmetry-selective nonrelativistic spin splitting in antiferromagnets driven by coherent phonons}} (\bibinfo {year} {2026}),\ \Eprint {https://arxiv.org/abs/2609.01844} {arXiv:2609.01844 [cond-mat.mtrl-sci]} \BibitemShut {NoStop}%
\bibitem [{\citenamefont {Yuan}\ \emph {et~al.}(2026)\citenamefont {Yuan}, \citenamefont {You}, \citenamefont {Disa},\ and\ \citenamefont {Rondinelli}}]{Yuan2026}%
  \BibitemOpen
  \bibfield  {author} {\bibinfo {author} {\bibfnamefont {L.}~\bibnamefont {Yuan}}, \bibinfo {author} {\bibfnamefont {C.}~\bibnamefont {You}}, \bibinfo {author} {\bibfnamefont {A.}~\bibnamefont {Disa}},\ and\ \bibinfo {author} {\bibfnamefont {J.~M.}\ \bibnamefont {Rondinelli}},\ }\href {https://doi.org/10.48550/arXiv.2607.10091} {\bibinfo {title} {Dynamical nonrelativistic spin splitting via {THz} nonlinear phononics}} (\bibinfo {year} {2026}),\ \Eprint {https://arxiv.org/abs/2607.10091} {arXiv:2607.10091 [cond-mat.mtrl-sci]} \BibitemShut {NoStop}%
\bibitem [{\citenamefont {Cardenas-Gamboa}\ \emph {et~al.}(2026)\citenamefont {Cardenas-Gamboa}, \citenamefont {Jayadeep}, \citenamefont {Leonardo}, \citenamefont {Fiete}, \citenamefont {van~den Brink},\ and\ \citenamefont {Vergniory}}]{Cardenas2026}%
  \BibitemOpen
  \bibfield  {author} {\bibinfo {author} {\bibfnamefont {J.}~\bibnamefont {Cardenas-Gamboa}}, \bibinfo {author} {\bibfnamefont {D.}~\bibnamefont {Jayadeep}}, \bibinfo {author} {\bibfnamefont {A.}~\bibnamefont {Leonardo}}, \bibinfo {author} {\bibfnamefont {G.~A.}\ \bibnamefont {Fiete}}, \bibinfo {author} {\bibfnamefont {J.}~\bibnamefont {van~den Brink}},\ and\ \bibinfo {author} {\bibfnamefont {M.~G.}\ \bibnamefont {Vergniory}},\ }\href {https://doi.org/10.48550/arXiv.2610.40410} {\bibinfo {title} {Light-induced chiral altermagnets from conventional antiferromagnets}} (\bibinfo {year} {2026}),\ \Eprint {https://arxiv.org/abs/2610.40410} {arXiv:2610.40410 [cond-mat.mtrl-sci]} \BibitemShut {NoStop}%
\bibitem [{\citenamefont {Wang}\ \emph {et~al.}(2026)\citenamefont {Wang}, \citenamefont {Wang},\ and\ \citenamefont {Meng}}]{Wang2026}%
  \BibitemOpen
  \bibfield  {author} {\bibinfo {author} {\bibfnamefont {C.}~\bibnamefont {Wang}}, \bibinfo {author} {\bibfnamefont {Y.}~\bibnamefont {Wang}},\ and\ \bibinfo {author} {\bibfnamefont {S.}~\bibnamefont {Meng}},\ }\href {https://doi.org/10.48550/arXiv.2607.13863} {\bibinfo {title} {Ultrafast altermagnetophononics}} (\bibinfo {year} {2026}),\ \Eprint {https://arxiv.org/abs/2607.13863} {arXiv:2607.13863 [cond-mat.mtrl-sci]} \BibitemShut {NoStop}%
\bibitem [{\citenamefont {McClarty}\ and\ \citenamefont {Rau}(2024)}]{McClarty2024}%
  \BibitemOpen
  \bibfield  {author} {\bibinfo {author} {\bibfnamefont {P.~A.}\ \bibnamefont {McClarty}}\ and\ \bibinfo {author} {\bibfnamefont {J.~G.}\ \bibnamefont {Rau}},\ }\bibfield  {title} {\bibinfo {title} {Landau theory of altermagnetism},\ }\href {https://doi.org/10.1103/PhysRevLett.132.176702} {\bibfield  {journal} {\bibinfo  {journal} {Phys. Rev. Lett.}\ }\textbf {\bibinfo {volume} {132}},\ \bibinfo {pages} {176702} (\bibinfo {year} {2024})}\BibitemShut {NoStop}%
\bibitem [{\citenamefont {Roig}\ \emph {et~al.}(2024)\citenamefont {Roig}, \citenamefont {Kreisel}, \citenamefont {Yu}, \citenamefont {Andersen},\ and\ \citenamefont {Agterberg}}]{Roig2024}%
  \BibitemOpen
  \bibfield  {author} {\bibinfo {author} {\bibfnamefont {M.}~\bibnamefont {Roig}}, \bibinfo {author} {\bibfnamefont {A.}~\bibnamefont {Kreisel}}, \bibinfo {author} {\bibfnamefont {Y.}~\bibnamefont {Yu}}, \bibinfo {author} {\bibfnamefont {B.~M.}\ \bibnamefont {Andersen}},\ and\ \bibinfo {author} {\bibfnamefont {D.~F.}\ \bibnamefont {Agterberg}},\ }\bibfield  {title} {\bibinfo {title} {Minimal models for altermagnetism},\ }\href {https://doi.org/10.1103/PhysRevB.110.144412} {\bibfield  {journal} {\bibinfo  {journal} {Phys. Rev. B}\ }\textbf {\bibinfo {volume} {110}},\ \bibinfo {pages} {144412} (\bibinfo {year} {2024})}\BibitemShut {NoStop}%
\bibitem [{\citenamefont {Liu}\ \emph {et~al.}(2022)\citenamefont {Liu}, \citenamefont {Li}, \citenamefont {Han}, \citenamefont {Wan},\ and\ \citenamefont {Liu}}]{Liu2022}%
  \BibitemOpen
  \bibfield  {author} {\bibinfo {author} {\bibfnamefont {P.}~\bibnamefont {Liu}}, \bibinfo {author} {\bibfnamefont {J.}~\bibnamefont {Li}}, \bibinfo {author} {\bibfnamefont {J.}~\bibnamefont {Han}}, \bibinfo {author} {\bibfnamefont {X.}~\bibnamefont {Wan}},\ and\ \bibinfo {author} {\bibfnamefont {Q.}~\bibnamefont {Liu}},\ }\bibfield  {title} {\bibinfo {title} {Spin-group symmetry in magnetic materials with negligible spin-orbit coupling},\ }\href {https://doi.org/10.1103/PhysRevX.12.021016} {\bibfield  {journal} {\bibinfo  {journal} {Phys. Rev. X}\ }\textbf {\bibinfo {volume} {12}},\ \bibinfo {pages} {021016} (\bibinfo {year} {2022})}\BibitemShut {NoStop}%
\bibitem [{\citenamefont {Born}\ and\ \citenamefont {Huang}(1996)}]{BornHuang}%
  \BibitemOpen
  \bibfield  {author} {\bibinfo {author} {\bibfnamefont {M.}~\bibnamefont {Born}}\ and\ \bibinfo {author} {\bibfnamefont {K.}~\bibnamefont {Huang}},\ }\href {https://doi.org/10.1093/oso/9780192670083.001.0001} {\emph {\bibinfo {title} {Dynamical Theory of Crystal Lattices}}}\ (\bibinfo  {publisher} {Oxford University Press},\ \bibinfo {address} {Oxford},\ \bibinfo {year} {1996})\ \bibinfo {note} {first published in 1954}\BibitemShut {NoStop}%
\bibitem [{\citenamefont {Gonze}\ and\ \citenamefont {Lee}(1997)}]{Gonze1997}%
  \BibitemOpen
  \bibfield  {author} {\bibinfo {author} {\bibfnamefont {X.}~\bibnamefont {Gonze}}\ and\ \bibinfo {author} {\bibfnamefont {C.}~\bibnamefont {Lee}},\ }\bibfield  {title} {\bibinfo {title} {Dynamical matrices, {Born} effective charges, dielectric permittivity tensors, and interatomic force constants from density-functional perturbation theory},\ }\href {https://doi.org/10.1103/PhysRevB.55.10355} {\bibfield  {journal} {\bibinfo  {journal} {Phys. Rev. B}\ }\textbf {\bibinfo {volume} {55}},\ \bibinfo {pages} {10355} (\bibinfo {year} {1997})}\BibitemShut {NoStop}%
\bibitem [{\citenamefont {Harrison}\ and\ \citenamefont {Straub}(1987)}]{HarrisonStraub}%
  \BibitemOpen
  \bibfield  {author} {\bibinfo {author} {\bibfnamefont {W.~A.}\ \bibnamefont {Harrison}}\ and\ \bibinfo {author} {\bibfnamefont {G.~K.}\ \bibnamefont {Straub}},\ }\bibfield  {title} {\bibinfo {title} {Electronic structure and properties of {$d$}- and {$f$}-shell-metal compounds},\ }\href {https://doi.org/10.1103/PhysRevB.36.2695} {\bibfield  {journal} {\bibinfo  {journal} {Phys. Rev. B}\ }\textbf {\bibinfo {volume} {36}},\ \bibinfo {pages} {2695} (\bibinfo {year} {1987})}\BibitemShut {NoStop}%
\bibitem [{\citenamefont {Brekke}\ \emph {et~al.}(2023)\citenamefont {Brekke}, \citenamefont {Brataas},\ and\ \citenamefont {Sudb{\o}}}]{Brekke2023}%
  \BibitemOpen
  \bibfield  {author} {\bibinfo {author} {\bibfnamefont {B.}~\bibnamefont {Brekke}}, \bibinfo {author} {\bibfnamefont {A.}~\bibnamefont {Brataas}},\ and\ \bibinfo {author} {\bibfnamefont {A.}~\bibnamefont {Sudb{\o}}},\ }\bibfield  {title} {\bibinfo {title} {Two-dimensional altermagnets: Superconductivity in a minimal microscopic model},\ }\href {https://doi.org/10.1103/PhysRevB.108.224421} {\bibfield  {journal} {\bibinfo  {journal} {Phys. Rev. B}\ }\textbf {\bibinfo {volume} {108}},\ \bibinfo {pages} {224421} (\bibinfo {year} {2023})}\BibitemShut {NoStop}%
\bibitem [{\citenamefont {Antonenko}\ \emph {et~al.}(2025)\citenamefont {Antonenko}, \citenamefont {Fernandes},\ and\ \citenamefont {Venderbos}}]{Antonenko2025}%
  \BibitemOpen
  \bibfield  {author} {\bibinfo {author} {\bibfnamefont {D.~S.}\ \bibnamefont {Antonenko}}, \bibinfo {author} {\bibfnamefont {R.~M.}\ \bibnamefont {Fernandes}},\ and\ \bibinfo {author} {\bibfnamefont {J.~W.~F.}\ \bibnamefont {Venderbos}},\ }\bibfield  {title} {\bibinfo {title} {Mirror {Chern} bands and {Weyl} nodal loops in altermagnets},\ }\href {https://doi.org/10.1103/PhysRevLett.134.096703} {\bibfield  {journal} {\bibinfo  {journal} {Phys. Rev. Lett.}\ }\textbf {\bibinfo {volume} {134}},\ \bibinfo {pages} {096703} (\bibinfo {year} {2025})}\BibitemShut {NoStop}%
\bibitem [{\citenamefont {Liu}\ \emph {et~al.}(2017)\citenamefont {Liu}, \citenamefont {Bromberger}, \citenamefont {Cartella}, \citenamefont {Gebert}, \citenamefont {F{\"{o}}rst},\ and\ \citenamefont {Cavalleri}}]{Liu2017}%
  \BibitemOpen
  \bibfield  {author} {\bibinfo {author} {\bibfnamefont {B.}~\bibnamefont {Liu}}, \bibinfo {author} {\bibfnamefont {H.}~\bibnamefont {Bromberger}}, \bibinfo {author} {\bibfnamefont {A.}~\bibnamefont {Cartella}}, \bibinfo {author} {\bibfnamefont {T.}~\bibnamefont {Gebert}}, \bibinfo {author} {\bibfnamefont {M.}~\bibnamefont {F{\"{o}}rst}},\ and\ \bibinfo {author} {\bibfnamefont {A.}~\bibnamefont {Cavalleri}},\ }\bibfield  {title} {\bibinfo {title} {Generation of narrowband, high-intensity, carrier-envelope phase-stable pulses tunable between 4 and 18 {THz}},\ }\href {https://doi.org/10.1364/OL.42.000129} {\bibfield  {journal} {\bibinfo  {journal} {Opt. Lett.}\ }\textbf {\bibinfo {volume} {42}},\ \bibinfo {pages} {129} (\bibinfo {year} {2017})}\BibitemShut {NoStop}%
\bibitem [{\citenamefont {Hirori}\ \emph {et~al.}(2011)\citenamefont {Hirori}, \citenamefont {Doi}, \citenamefont {Blanchard},\ and\ \citenamefont {Tanaka}}]{Hirori2011}%
  \BibitemOpen
  \bibfield  {author} {\bibinfo {author} {\bibfnamefont {H.}~\bibnamefont {Hirori}}, \bibinfo {author} {\bibfnamefont {A.}~\bibnamefont {Doi}}, \bibinfo {author} {\bibfnamefont {F.}~\bibnamefont {Blanchard}},\ and\ \bibinfo {author} {\bibfnamefont {K.}~\bibnamefont {Tanaka}},\ }\bibfield  {title} {\bibinfo {title} {Single-cycle terahertz pulses with amplitudes exceeding 1 {MV/cm} generated by optical rectification in {LiNbO$_3$}},\ }\href {https://doi.org/10.1063/1.3560062} {\bibfield  {journal} {\bibinfo  {journal} {Appl. Phys. Lett.}\ }\textbf {\bibinfo {volume} {98}},\ \bibinfo {pages} {091106} (\bibinfo {year} {2011})}\BibitemShut {NoStop}%
\bibitem [{\citenamefont {Kampfrath}\ \emph {et~al.}(2013)\citenamefont {Kampfrath}, \citenamefont {Tanaka},\ and\ \citenamefont {Nelson}}]{Kampfrath2013}%
  \BibitemOpen
  \bibfield  {author} {\bibinfo {author} {\bibfnamefont {T.}~\bibnamefont {Kampfrath}}, \bibinfo {author} {\bibfnamefont {K.}~\bibnamefont {Tanaka}},\ and\ \bibinfo {author} {\bibfnamefont {K.~A.}\ \bibnamefont {Nelson}},\ }\bibfield  {title} {\bibinfo {title} {Resonant and nonresonant control over matter and light by intense terahertz transients},\ }\href {https://doi.org/10.1038/nphoton.2013.184} {\bibfield  {journal} {\bibinfo  {journal} {Nat. Photonics}\ }\textbf {\bibinfo {volume} {7}},\ \bibinfo {pages} {680} (\bibinfo {year} {2013})}\BibitemShut {NoStop}%
\bibitem [{\citenamefont {F{\"{o}}rst}\ \emph {et~al.}(2011)\citenamefont {F{\"{o}}rst}, \citenamefont {Manzoni}, \citenamefont {Kaiser}, \citenamefont {Tomioka}, \citenamefont {Tokura}, \citenamefont {Merlin},\ and\ \citenamefont {Cavalleri}}]{Forst2011}%
  \BibitemOpen
  \bibfield  {author} {\bibinfo {author} {\bibfnamefont {M.}~\bibnamefont {F{\"{o}}rst}}, \bibinfo {author} {\bibfnamefont {C.}~\bibnamefont {Manzoni}}, \bibinfo {author} {\bibfnamefont {S.}~\bibnamefont {Kaiser}}, \bibinfo {author} {\bibfnamefont {Y.}~\bibnamefont {Tomioka}}, \bibinfo {author} {\bibfnamefont {Y.}~\bibnamefont {Tokura}}, \bibinfo {author} {\bibfnamefont {R.}~\bibnamefont {Merlin}},\ and\ \bibinfo {author} {\bibfnamefont {A.}~\bibnamefont {Cavalleri}},\ }\bibfield  {title} {\bibinfo {title} {Nonlinear phononics as an ultrafast route to lattice control},\ }\href {https://doi.org/10.1038/nphys2055} {\bibfield  {journal} {\bibinfo  {journal} {Nat. Phys.}\ }\textbf {\bibinfo {volume} {7}},\ \bibinfo {pages} {854} (\bibinfo {year} {2011})}\BibitemShut {NoStop}%
\bibitem [{\citenamefont {Disa}\ \emph {et~al.}(2021)\citenamefont {Disa}, \citenamefont {Nova},\ and\ \citenamefont {Cavalleri}}]{Disa2021}%
  \BibitemOpen
  \bibfield  {author} {\bibinfo {author} {\bibfnamefont {A.~S.}\ \bibnamefont {Disa}}, \bibinfo {author} {\bibfnamefont {T.~F.}\ \bibnamefont {Nova}},\ and\ \bibinfo {author} {\bibfnamefont {A.}~\bibnamefont {Cavalleri}},\ }\bibfield  {title} {\bibinfo {title} {Engineering crystal structures with light},\ }\href {https://doi.org/10.1038/s41567-021-01366-1} {\bibfield  {journal} {\bibinfo  {journal} {Nat. Phys.}\ }\textbf {\bibinfo {volume} {17}},\ \bibinfo {pages} {1087} (\bibinfo {year} {2021})}\BibitemShut {NoStop}%
\bibitem [{\citenamefont {Freericks}\ \emph {et~al.}(2009)\citenamefont {Freericks}, \citenamefont {Krishnamurthy},\ and\ \citenamefont {Pruschke}}]{Freericks2009}%
  \BibitemOpen
  \bibfield  {author} {\bibinfo {author} {\bibfnamefont {J.~K.}\ \bibnamefont {Freericks}}, \bibinfo {author} {\bibfnamefont {H.~R.}\ \bibnamefont {Krishnamurthy}},\ and\ \bibinfo {author} {\bibfnamefont {T.}~\bibnamefont {Pruschke}},\ }\bibfield  {title} {\bibinfo {title} {Theoretical description of time-resolved photoemission spectroscopy: Application to pump-probe experiments},\ }\href {https://doi.org/10.1103/PhysRevLett.102.136401} {\bibfield  {journal} {\bibinfo  {journal} {Phys. Rev. Lett.}\ }\textbf {\bibinfo {volume} {102}},\ \bibinfo {pages} {136401} (\bibinfo {year} {2009})}\BibitemShut {NoStop}%
\bibitem [{\citenamefont {Boschini}\ \emph {et~al.}(2024)\citenamefont {Boschini}, \citenamefont {Zonno},\ and\ \citenamefont {Damascelli}}]{Boschini2024}%
  \BibitemOpen
  \bibfield  {author} {\bibinfo {author} {\bibfnamefont {F.}~\bibnamefont {Boschini}}, \bibinfo {author} {\bibfnamefont {M.}~\bibnamefont {Zonno}},\ and\ \bibinfo {author} {\bibfnamefont {A.}~\bibnamefont {Damascelli}},\ }\bibfield  {title} {\bibinfo {title} {Time-resolved {ARPES} studies of quantum materials},\ }\href {https://doi.org/10.1103/RevModPhys.96.015003} {\bibfield  {journal} {\bibinfo  {journal} {Rev. Mod. Phys.}\ }\textbf {\bibinfo {volume} {96}},\ \bibinfo {pages} {015003} (\bibinfo {year} {2024})}\BibitemShut {NoStop}%
\bibitem [{\citenamefont {Gerber}\ \emph {et~al.}(2017)\citenamefont {Gerber}, \citenamefont {Yang}, \citenamefont {Zhu}, \citenamefont {Soifer}, \citenamefont {Sobota}, \citenamefont {Rebec}, \citenamefont {Lee}, \citenamefont {Jia}, \citenamefont {Moritz}, \citenamefont {Jia}, \citenamefont {Gauthier}, \citenamefont {Li}, \citenamefont {Leuenberger}, \citenamefont {Zhang}, \citenamefont {Chaix}, \citenamefont {Li}, \citenamefont {Jang}, \citenamefont {Lee}, \citenamefont {Yi}, \citenamefont {Dakovski}, \citenamefont {Song}, \citenamefont {Glownia}, \citenamefont {Nelson}, \citenamefont {Kim}, \citenamefont {Chuang}, \citenamefont {Hussain}, \citenamefont {Moore}, \citenamefont {Devereaux}, \citenamefont {Lee}, \citenamefont {Kirchmann},\ and\ \citenamefont {Shen}}]{Gerber2017}%
  \BibitemOpen
  \bibfield  {author} {\bibinfo {author} {\bibfnamefont {S.}~\bibnamefont {Gerber}}, \bibinfo {author} {\bibfnamefont {S.-L.}\ \bibnamefont {Yang}}, \bibinfo {author} {\bibfnamefont {D.}~\bibnamefont {Zhu}}, \bibinfo {author} {\bibfnamefont {H.}~\bibnamefont {Soifer}}, \bibinfo {author} {\bibfnamefont {J.~A.}\ \bibnamefont {Sobota}}, \bibinfo {author} {\bibfnamefont {S.}~\bibnamefont {Rebec}}, \bibinfo {author} {\bibfnamefont {J.~J.}\ \bibnamefont {Lee}}, \bibinfo {author} {\bibfnamefont {T.}~\bibnamefont {Jia}}, \bibinfo {author} {\bibfnamefont {B.}~\bibnamefont {Moritz}}, \bibinfo {author} {\bibfnamefont {C.}~\bibnamefont {Jia}}, \bibinfo {author} {\bibfnamefont {A.}~\bibnamefont {Gauthier}}, \bibinfo {author} {\bibfnamefont {Y.}~\bibnamefont {Li}}, \bibinfo {author} {\bibfnamefont {D.}~\bibnamefont {Leuenberger}}, \bibinfo {author} {\bibfnamefont {Y.}~\bibnamefont {Zhang}}, \bibinfo {author} {\bibfnamefont {L.}~\bibnamefont {Chaix}}, \bibinfo {author} {\bibfnamefont {W.}~\bibnamefont {Li}}, \bibinfo
  {author} {\bibfnamefont {H.}~\bibnamefont {Jang}}, \bibinfo {author} {\bibfnamefont {J.-S.}\ \bibnamefont {Lee}}, \bibinfo {author} {\bibfnamefont {M.}~\bibnamefont {Yi}}, \bibinfo {author} {\bibfnamefont {G.~L.}\ \bibnamefont {Dakovski}}, \bibinfo {author} {\bibfnamefont {S.}~\bibnamefont {Song}}, \bibinfo {author} {\bibfnamefont {J.~M.}\ \bibnamefont {Glownia}}, \bibinfo {author} {\bibfnamefont {S.}~\bibnamefont {Nelson}}, \bibinfo {author} {\bibfnamefont {K.~W.}\ \bibnamefont {Kim}}, \bibinfo {author} {\bibfnamefont {Y.-D.}\ \bibnamefont {Chuang}}, \bibinfo {author} {\bibfnamefont {Z.}~\bibnamefont {Hussain}}, \bibinfo {author} {\bibfnamefont {R.~G.}\ \bibnamefont {Moore}}, \bibinfo {author} {\bibfnamefont {T.~P.}\ \bibnamefont {Devereaux}}, \bibinfo {author} {\bibfnamefont {W.-S.}\ \bibnamefont {Lee}}, \bibinfo {author} {\bibfnamefont {P.~S.}\ \bibnamefont {Kirchmann}},\ and\ \bibinfo {author} {\bibfnamefont {Z.-X.}\ \bibnamefont {Shen}},\ }\bibfield  {title} {\bibinfo {title} {Femtosecond
  electron-phonon lock-in by photoemission and x-ray free-electron laser},\ }\href {https://doi.org/10.1126/science.aak9946} {\bibfield  {journal} {\bibinfo  {journal} {Science}\ }\textbf {\bibinfo {volume} {357}},\ \bibinfo {pages} {71} (\bibinfo {year} {2017})}\BibitemShut {NoStop}%
\bibitem [{\citenamefont {Souza}\ \emph {et~al.}(2002)\citenamefont {Souza}, \citenamefont {{\'{I}}{\~{n}}iguez},\ and\ \citenamefont {Vanderbilt}}]{Souza2002}%
  \BibitemOpen
  \bibfield  {author} {\bibinfo {author} {\bibfnamefont {I.}~\bibnamefont {Souza}}, \bibinfo {author} {\bibfnamefont {J.}~\bibnamefont {{\'{I}}{\~{n}}iguez}},\ and\ \bibinfo {author} {\bibfnamefont {D.}~\bibnamefont {Vanderbilt}},\ }\bibfield  {title} {\bibinfo {title} {First-principles approach to insulators in finite electric fields},\ }\href {https://doi.org/10.1103/PhysRevLett.89.117602} {\bibfield  {journal} {\bibinfo  {journal} {Phys. Rev. Lett.}\ }\textbf {\bibinfo {volume} {89}},\ \bibinfo {pages} {117602} (\bibinfo {year} {2002})}\BibitemShut {NoStop}%
\bibitem [{\citenamefont {Seifert}\ \emph {et~al.}(2016)\citenamefont {Seifert}, \citenamefont {Jaiswal}, \citenamefont {Martens}, \citenamefont {Hannegan}, \citenamefont {Braun}, \citenamefont {Maldonado}, \citenamefont {Freimuth}, \citenamefont {Kronenberg}, \citenamefont {Henrizi}, \citenamefont {Radu}, \citenamefont {Beaurepaire}, \citenamefont {Mokrousov}, \citenamefont {Oppeneer}, \citenamefont {Jourdan}, \citenamefont {Jakob}, \citenamefont {Turchinovich}, \citenamefont {Hayden}, \citenamefont {Wolf}, \citenamefont {M{\"{u}}nzenberg}, \citenamefont {Kl{\"{a}}ui},\ and\ \citenamefont {Kampfrath}}]{Seifert2016}%
  \BibitemOpen
  \bibfield  {author} {\bibinfo {author} {\bibfnamefont {T.}~\bibnamefont {Seifert}}, \bibinfo {author} {\bibfnamefont {S.}~\bibnamefont {Jaiswal}}, \bibinfo {author} {\bibfnamefont {U.}~\bibnamefont {Martens}}, \bibinfo {author} {\bibfnamefont {J.}~\bibnamefont {Hannegan}}, \bibinfo {author} {\bibfnamefont {L.}~\bibnamefont {Braun}}, \bibinfo {author} {\bibfnamefont {P.}~\bibnamefont {Maldonado}}, \bibinfo {author} {\bibfnamefont {F.}~\bibnamefont {Freimuth}}, \bibinfo {author} {\bibfnamefont {A.}~\bibnamefont {Kronenberg}}, \bibinfo {author} {\bibfnamefont {J.}~\bibnamefont {Henrizi}}, \bibinfo {author} {\bibfnamefont {I.}~\bibnamefont {Radu}}, \bibinfo {author} {\bibfnamefont {E.}~\bibnamefont {Beaurepaire}}, \bibinfo {author} {\bibfnamefont {Y.}~\bibnamefont {Mokrousov}}, \bibinfo {author} {\bibfnamefont {P.~M.}\ \bibnamefont {Oppeneer}}, \bibinfo {author} {\bibfnamefont {M.}~\bibnamefont {Jourdan}}, \bibinfo {author} {\bibfnamefont {G.}~\bibnamefont {Jakob}}, \bibinfo {author} {\bibfnamefont
  {D.}~\bibnamefont {Turchinovich}}, \bibinfo {author} {\bibfnamefont {L.~M.}\ \bibnamefont {Hayden}}, \bibinfo {author} {\bibfnamefont {M.}~\bibnamefont {Wolf}}, \bibinfo {author} {\bibfnamefont {M.}~\bibnamefont {M{\"{u}}nzenberg}}, \bibinfo {author} {\bibfnamefont {M.}~\bibnamefont {Kl{\"{a}}ui}},\ and\ \bibinfo {author} {\bibfnamefont {T.}~\bibnamefont {Kampfrath}},\ }\bibfield  {title} {\bibinfo {title} {Efficient metallic spintronic emitters of ultrabroadband terahertz radiation},\ }\href {https://doi.org/10.1038/nphoton.2016.91} {\bibfield  {journal} {\bibinfo  {journal} {Nat. Photonics}\ }\textbf {\bibinfo {volume} {10}},\ \bibinfo {pages} {483} (\bibinfo {year} {2016})}\BibitemShut {NoStop}%
\bibitem [{\citenamefont {L{\"{o}}wdin}(1951)}]{Lowdin1951}%
  \BibitemOpen
  \bibfield  {author} {\bibinfo {author} {\bibfnamefont {P.-O.}\ \bibnamefont {L{\"{o}}wdin}},\ }\bibfield  {title} {\bibinfo {title} {A note on the quantum-mechanical perturbation theory},\ }\href {https://doi.org/10.1063/1.1748067} {\bibfield  {journal} {\bibinfo  {journal} {J. Chem. Phys.}\ }\textbf {\bibinfo {volume} {19}},\ \bibinfo {pages} {1396} (\bibinfo {year} {1951})}\BibitemShut {NoStop}%
\end{thebibliography}
%
\end{document}